\documentclass[reprint, amsmath, amssymb, aps, prb, superscriptaddress, longbibliography, nofootinbib]{revtex4-2}

\usepackage[utf8]{inputenc}
\usepackage[T1]{fontenc}
\usepackage{graphicx}
\usepackage{xcolor}
\usepackage{enumitem}
\usepackage{tikz}
\usetikzlibrary{decorations.markings,arrows.meta}

\usepackage{physics}
\usepackage{siunitx}

\newcommand{\up}{\uparrow}
\newcommand{\down}{\downarrow}
\DeclareMathOperator{\sgn}{sgn}
\DeclareMathOperator{\Aut}{Aut}

\newcommand{\Aop}{{\hat{A}}}
\newcommand{\Bop}{{\hat{B}}}
\newcommand{\Hop}{{\hat{H}}}
\newcommand{\Oop}{{\hat{O}}}
\newcommand{\Top}{{\hat{T}}}
\newcommand{\Vop}{{\hat{V}}}
\newcommand{\cop}{{\hat{c}}}
\newcommand{\cdag}{\hat{c}^\dagger}
\newcommand{\jop}{{\hat{j}}}
\newcommand{\nop}{{\hat{n}}}
\newcommand{\omegaop}{{\hat{\omega}}}

\NewDocumentCommand{\din}{ e{^} m }{%
  \IfNoValueTF{#1}%
    {\dd #2 \,}%
    {\dd^{#1} #2 \,}%
}

\usepackage[colorlinks=true,linkcolor=blue!60!black,citecolor=blue!60!black,urlcolor=blue!60!black]{hyperref}
\usepackage{orcidlink} % after hyperref: it loads hyperref itself

\graphicspath{{../figures/}{figures/}}

\newcommand{\bb}{\bar\beta}
\newcommand{\ii}{\mathrm{i}} % imaginary unit (upright)
\setlist[itemize]{leftmargin=*,itemsep=1pt,topsep=2pt,parsep=0pt}

\tikzset{
  vert/.style={circle,draw,fill=gray!35,inner sep=0pt,minimum size=7pt},
  hop/.style={line width=0.6pt,postaction={decorate},
    decoration={markings,mark=at position 0.6 with {\arrow{Stealth[length=4.5pt]}}}},
  ext/.style={hop,dashed},
  lbl/.style={font=\scriptsize,inner sep=1pt},
}

\begin{document}

\title{Analytic strong-coupling expansion of the Hubbard model:\\
high-order series in the thermodynamic limit and real-frequency spectra}

\newcommand{\EP}
{\affiliation{CPHT, CNRS, École Polytechnique, Institut Polytechnique de Paris, 91120 Palaiseau, France}}
\newcommand{\CDF}
{\affiliation{Collège de France, Université PSL, 11 place Marcelin Berthelot, 75005 Paris, France}}
\newcommand{\CCQ}
{\affiliation{Center for Computational Quantum Physics, Flatiron Institute, 162 5th Avenue, New York, New York 10010, USA}}
\newcommand{\CEA}
{\affiliation{Université Paris–Saclay, CNRS, CEA, Institut de Physique Théorique, 91191 Gif-sur-Yvette, France}}

\author{Louis Sharma\orcidlink{0009-0002-1678-4316}}
\EP
\CDF
\author{Olivier Parcollet\orcidlink{0000-0002-0389-2660}}
\CCQ
\CEA
\author{Michel Ferrero\orcidlink{0000-0003-1882-2881}}
\EP
\CDF

\begin{abstract}
    We implement Metzner's strong-coupling expansion of the two-dimensional Hubbard model around the atomic limit. All imaginary-time integrals are evaluated in closed form using residue calculus. As a result, we obtain the series coefficients of the grand potential and the momentum-resolved Green's function directly in the thermodynamic limit, as symbolic functions of the interaction, chemical potential and temperature. At $U/t=8$, a fixed-density resummation of the series to order 12 in the hopping reproduces the equation of state of numerical linked-cluster expansions down to $T/t=0.25$. At each order, the Matsubara Green's function is given by a rational function with poles at the atomic-limit excitation energies, which determines the series coefficients of the spectral moments. These moments can be used to construct a continued fraction representation of the Green's function, allowing us to extract the spectral function on the real axis. At $T/t = 4/3$ and $n=0.8$, the local spectral function agrees with dynamical mean-field theory (DMFT) from $U/t = 2$ to $16$, since the self-energy is local to within a few percent, and develops a gap between the Hubbard bands as $U$ increases. The method naturally extends to two-particle correlation functions: at $U/t = 10$, the optical conductivity agrees with the finite-temperature Lanczos method, whereas the DMFT bubble, which neglects vertex corrections, underestimates the dc conductivity by 30 to 45\% even at these high temperatures.
\end{abstract}

\maketitle

% =====================================================================

\begin{figure*}[ht!]
    \centering
    \includegraphics[width=\textwidth]{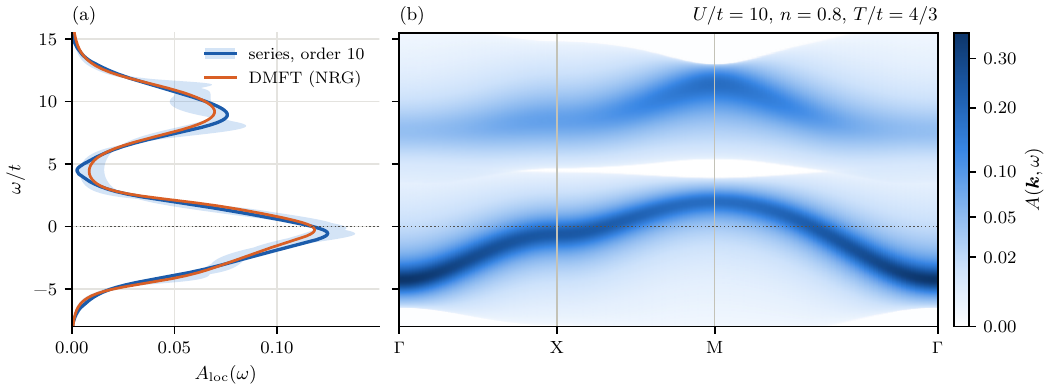}
    \caption{Local and momentum-resolved spectral function at $U/t = 10$, $n = 0.8$, $T/t = 4/3$. Panel (a): local spectral function $A_{\mathrm{loc}}(\omega)$. The local spectral function is obtained from the continued fraction representation of $G_\sigma(\vb*k,z)$ at every $\vb*k$ point, and then integrated over the Brillouin zone. Shaded: range over the continued-fraction closures consistent with the Matsubara data and the sum rules (per-band fractions of depths 2 and 3, each with a constant and a linear terminator, and a single fraction of depth 5 with a constant terminator); solid: per-band depth 2 with a constant terminator; orange: DMFT with NRG data for comparison. Panel (b): momentum-resolved spectral function $A(\vb*k,\omega)$ along a high-symmetry path in the Brillouin zone, constructed using a depth-2 per-band continued fraction.}
    \label{fig:spectral_intro}
\end{figure*}

\section{Introduction}
\label{sec:introduction}
The Hubbard model~\cite{hubbard1963} is a paradigmatic description of strongly correlated electrons in solids. In two dimensions, no single method controls its whole phase diagram despite decades of research~\cite{arovas2022,qin2022}, and the regime where the interaction exceeds the bandwidth is among the hardest to reach. There, it is natural to start from the atomic limit, where the problem is solved exactly, and to treat the hopping as the perturbation. The goal of this work is to push such a strong-coupling expansion to high orders, directly in the thermodynamic limit, and to obtain from it both thermodynamic properties and real-frequency spectra.

Numerous methods have been developed to address the Hubbard model~\cite{leblanc2015}. Quantum Monte Carlo (QMC) methods, such as determinant QMC (DQMC)~\cite{Blankenbecler1981,Hirsch1983,White1989}, determinant diagrammatic Monte Carlo (DDMC)~\cite{gull2011,rubtsov2005,burovski2006fermi} and auxiliary-field quantum Monte Carlo (AFQMC)~\cite{he2019}, can reach low temperatures, but are limited to finite lattices and suffer from the sign problem. They also require numerical analytic continuation, an ill-posed problem~\cite{jarrell1996}, to obtain real-frequency spectra. Diagrammatic Monte Carlo~\cite{vanhoucke2010} works directly in the thermodynamic limit. When formulated as an expansion in the interaction, it has been used to directly compute real-frequency spectra, but was limited to low orders~\cite{taheridehkordi2019,ferrero2020real,taheridehkordi2020susc,vucicevic2020}. The Connected Determinant (CDet) algorithm~\cite{rossi2017} reaches higher orders by efficiently summing all connected diagrams, but it is controlled only at weak to intermediate coupling~\cite{vsimkovic2024origin} and, being formulated in imaginary time, requires numerical analytic continuation. Dynamical mean-field theory (DMFT)~\cite{georges1996} solved with real-frequency quantum impurity solvers, such as the numerical renormalization group, can give direct access to spectral properties~\cite{bulla2001,deng2013}. However, it is an approximation for the 2d Hubbard model based on the assumption of a purely local self-energy. The finite-temperature Lanczos method~\cite{jaklic1994} also works directly in real frequency, but is limited to small clusters, and hence to discrete spectra at a few $\vb*k$ points in the Brillouin zone. It has been used to compute transport properties at high temperatures~\cite{vucicevicftlm2019,vranic2020charge}. Finally, numerical linked-cluster expansions (NLCE)~\cite{rigol2006,tang2013short} are closest to our approach: they work directly in the thermodynamic limit, converge better at strong coupling and give access to real-frequency quantities. However, they are limited to clusters of up to 9 sites (8 sites for dynamics) and require a separate simulation for each value of the interaction $U$. Thermodynamic properties can be computed down to $T/t = 0.25$ at $U/t = 8$~\cite{khatami2011}, but dynamics is accessible only at short times, so that fits are needed to extract, e.g., the optical conductivity~\cite{pham2026spin}.

Our approach builds on the expansion in the hopping around the atomic limit. In 1967, Hubbard~\cite{hubbard1967electronatomic} constructed such an expansion by adapting the diagrammatic technique for the Heisenberg ferromagnet~\cite{stinchcombe1963thermodynamic}, which rests on Kubo's generalized cumulant expansion~\cite{kubo1962}. In 1991, Metzner~\cite{metzner1991} developed a linked-cluster formalism with atomic cumulants as vertices.

Recently, similar series expansions have been used to compute dynamical response functions of quantum spin systems to high orders~\cite{HTEbjorn2026,HTEbjorn2026_2,HTEfitzner2026}. For the Hubbard model at finite $U$, thermodynamic quantities are known to orders $8$ to $10$~\cite{haaf1992,henderson1992,deleo2011}, but real-frequency quantities, such as the spectral function and the moments of the conductivity, have only been computed to low orders~\cite{pairault1998,pairault2000,perepelitsky2016}. Higher orders have been reached at $U=\infty$, where the Green's function and the spectral function are known to order $8$~\cite{khatami2014Uinf}, or by sampling the diagrams stochastically, which still requires numerical analytic continuation~\cite{carlstrom2021,carlstrom2023}.

The main challenge of finite-$U$ expansions is the evaluation of the imaginary-time integrals. Their integrand is a sum of exponentials in $U$ changing with every time ordering. Only at $U=\infty$, where double occupancy is forbidden, do these integrals reduce to simple polynomials~\cite{metzner1991,khatami2014Uinf}. Here, we evaluate them in closed form at finite $U$ by residue calculus, as was done for the weak-coupling expansion~\cite{taheridehkordi2019,ferrero2020real,taheridehkordi2020grouping,vucicevic2020}.

In the following, we first provide the diagrammatic rules for the expansion of the partition function in the presence of sources. This framework is based on Metzner's formalism~\cite{metzner1991} and gives the expansion of any observable around the atomic limit. We then provide closed-form expressions for the imaginary-time integrals of the diagrams that appear in the series for the grand potential and the one-particle Green's function. Our method yields exact series coefficients in the thermodynamic limit, as symbolic functions of the interaction $U$, the chemical potential $\mu$ and the inverse temperature $\beta$. As an application, we compute the density as a function of $\mu$ to order $12$ in the hopping, and the one-particle Green's function to order $10$. In both cases, there are few enough diagrams for the coefficients to be computed exactly, without stochastic sampling. Since the expansion is formulated in imaginary time, it yields the Green's function at Matsubara frequencies. At each order, however, these values are those of a rational function of the complex frequency, with poles at the atomic-limit excitation energies, which fixes the series coefficients of the spectral moments. From these moments, we build a continued fraction~\cite{haydock1972,viswanath1994recursion}, which is evaluated directly on the real axis without numerical analytic continuation. An example of the resulting spectral function, both local and momentum-resolved, is shown in Fig.~\ref{fig:spectral_intro}. The method is controlled at high temperatures: the density at $U/t = 8$ agrees with NLCE down to $T/t \approx 0.25$, while the spectral function requires $T/t \gtrsim 1$.

The paper is organized as follows. Sections~\ref{sec:expansion}--\ref{sec:real_frequency} present the diagrammatic rules, the closed-form evaluation of the time integrals, and the construction of the real-frequency Green's function. Section~\ref{sec:results} presents results for the density and the spectral function. Section~\ref{sec:conclusion} concludes and presents a first result for the optical conductivity.
% =====================================================================
\section{Expansion around the atomic limit}
\label{sec:expansion}
\subsection{Model and generating functional}
The single-band Hubbard model on a square lattice is defined by the Hamiltonian
\begin{equation}
    \Hop = \sum_{\vb*r,\vb*r', \sigma} t_{\vb*r\vb*r'} \cdag_{\vb*r\sigma} \cop_{\vb*r'\sigma} + U \sum_{\vb*r} \nop_{\vb*r\up} \nop_{\vb*r\down} - \mu \sum_{\vb*r,\sigma} \nop_{\vb*r\sigma}.
    \label{eq:hubbard_hamiltonian}
\end{equation}
The Hamiltonian is split as $\Hop = \Hop_0 + \Vop$, where $\Hop_0 = \sum_{\vb*r} \Hop_{\mathrm{at},\vb*r}$ is the atomic Hamiltonian, and $\Vop$ contains the hopping terms. The atomic Hamiltonian at a given site has four eigenstates in the occupation number basis. Their energies are $E_\alpha = Ud_\alpha - \mu N_\alpha$, where $d_\alpha$ is the double occupancy and $N_\alpha$ is the total number of particles in state $\ket{\alpha}$. 

A series expansion in the hopping $t$ for observables is obtained in the imaginary-time interaction picture with respect to $\Hop_0$. At inverse temperature $\beta$, we introduce a bilocal source $K$ and define the generalized partition function $Z[K]$
\begin{equation}
    \begin{gathered}
    \frac{Z[K]}{Z_0} = \expval*{\Top_\tau e^{-\Vop[K]}}_0 \\
    \Vop[K] = \int_0^\beta \din{\tau}\int_0^\beta \din{\tau'}\sum_{\vb*r,\vb*r',\sigma} K^\sigma_{\vb*r\vb*r'}(\tau,\tau') \cdag_{\vb*r\sigma}(\tau) \cop_{\vb*r'\sigma}(\tau').
    \end{gathered}
    \label{def:generalized_partition_function}
\end{equation}
Defining the source $K_{\vb*r\vb*r'}^\sigma(\tau,\tau') = t_{\vb*r\vb*r'} \delta(\tau-\tau') + J_{\vb*r\vb*r'}^\sigma(\tau,\tau')$, the series for the partition function $Z$ is recovered by setting $J=0$, while the series for the Green's function is
\begin{equation}
    G_\sigma(\vb*r,\tau) = \expval*{\Top_\tau \cdag_{\vb 0 \sigma}(0) \cop_{\vb*r\sigma}(\tau)} = -\eval{\frac{\delta \ln Z[K]}{\delta J^\sigma_{\vb 0\vb*r}(0,\tau)}}_{J=0}.
    \label{eq:green_function_derivative}
\end{equation}
Expanding the exponential in Eq.~\eqref{def:generalized_partition_function} gives a Dyson series in $K$ for the partition function
\begin{widetext}
\begin{equation}
    \begin{gathered}
    \frac{Z[K]}{Z_0} = \sum_{n=0}^\infty \frac{(-1)^n}{n!} \int_0^\beta \din{\tau_1} \int_0^\beta \din{\tau_{1'}} \cdots \int_0^\beta \din{\tau_n} \int_0^\beta \din{\tau_{n'}} \sum_{\vb*r_1,\vb*r_{1'},\sigma_1} \cdots \sum_{\vb*r_n,\vb*r_{n'},\sigma_n} K^{\sigma_1}_{\vb*r_{1'}\vb*r_1}(\tau_{1'},\tau_1) \cdots K^{\sigma_n}_{\vb*r_{n'}\vb*r_n}(\tau_{n'},\tau_n) \times \\
     \expval{\Top_\tau \cdag_{\vb*r_{1'}\sigma_1}(\tau_{1'}) \cop_{\vb*r_1\sigma_1}(\tau_1) \cdots \cdag_{\vb*r_{n'}\sigma_n}(\tau_{n'}) \cop_{\vb*r_n\sigma_n}(\tau_n)}_0.
    \label{eq:dyson_series_Z_K}
    \end{gathered}
\end{equation}
\end{widetext}
The time ordered expectation values appearing in the Dyson series are nothing but the $n$-particle unperturbed Green's functions
\begin{equation}
    \begin{gathered}
    G^0_n(x_1, \dots, x_n \mid x_{1'}, \dots, x_{n'}) = \\
    \expval{\Top_\tau \cdag(x_{1'}) \cop(x_1) \cdots \cdag(x_{n'}) \cop(x_n)}_0,
    \end{gathered}
\end{equation}
where $x_i = (\vb*r_i, \tau_i, \sigma_i)$ and $x_{i'} = (\vb*r_{i'}, \tau_{i'}, \sigma_i)$. From now on, $x$ is the set of all $x_i$ and $x'$ the set of all $x_{i'}$.
\subsection{Cumulants}
The unperturbed $n$-particle Green's functions are defined by taking functional derivatives of a generating functional $M[\xi, \bar \xi]$, where $\xi$ and $\bar \xi$ are elements of a Grassmann algebra~\cite{negele2018quantum}. The generating functional is defined as
\begin{equation}
    \begin{split}
    M[\xi, \bar \xi] = \biggl\langle \Top_\tau \exp\biggl[ &-\int_0^\beta \din{\tau} \sum_{\vb*r,\sigma} \bigl( \bar \xi_{\vb*r\sigma}(\tau) \cop_{\vb*r\sigma}(\tau) \\
    &+ \xi_{\vb*r\sigma}(\tau) \cdag_{\vb*r\sigma}(\tau) \bigr) \biggr] \biggr\rangle_0.
    \end{split}
\end{equation}
The $n$-particle Green's function and cumulants are then given by
\begin{align}
    G^0_n(x\mid x') &= \eval{ \frac{\delta^{2n} M[\xi,\bar \xi]}{\delta \xi(x_{1'}) \delta \bar \xi(x_1) \cdots \delta \xi(x_{n'}) \delta \bar \xi(x_n)} }_{\xi = \bar \xi = 0}, \\
    C^0_n(x\mid x') &= \eval{ \frac{\delta^{2n} \ln M[\xi,\bar \xi]}{\delta \xi(x_{1'}) \delta \bar \xi(x_1) \cdots \delta \xi(x_{n'}) \delta \bar \xi(x_n)} }_{\xi = \bar \xi = 0}.
\end{align}
The multivariate Fa\`a di Bruno formula (App.~\ref{app:faa_di_bruno}) with Grassmann derivatives provides an expansion of $G^0_n$ as sums of products of cumulants $C^0_m$ with $m \leq n$
\begin{equation}
    G^0_n(x \mid x' ) = \sum_{\mathcal P \in \Pi_n} \epsilon(\mathcal P) \prod_{B \in \mathcal P} C^0_{m_B}(x(B) \mid x'(B)),
    \label{eq:moment_cumulant_expansion}
\end{equation}
where $\Pi_n$ denotes the set of balanced partitions of the labels $\{1, \dots, n, 1', \dots, n'\}$, $B$ is a block of the partition $\mathcal P$, $m_B = |B|/2$ is the size of the block $B$, $\epsilon(\mathcal P)$ is the pairing sign of the partition and $x(B)$, $x'(B)$ are the configurations corresponding to the labels in the block $B$.
Inserting Eq.~\eqref{eq:moment_cumulant_expansion} into the Dyson series gives 
\begin{equation}
    \begin{gathered}
    \frac{Z[K]}{Z_0} = \sum_{n=0}^\infty \frac{(-1)^n}{n!} \sum_{\mathcal P \in \Pi_n} \epsilon(\mathcal P) \int \din{x} \din{x'} \mathcal{K}(x',x)\\
     \prod_{B \in \mathcal P} C^0(x(B) \mid x'(B)),
    \end{gathered}
    \label{eq:dyson_series_cumulants}
\end{equation}
where $\int \din{x} \din{x'} = \prod_{i=1}^n \sum_{\vb*r_i, \vb*r_{i'}, \sigma_i} \int_0^\beta \din{\tau_i} \int_0^\beta \din{\tau_{i'}}$ and $\mathcal{K}(x',x) = \prod_{i=1}^n K^{\sigma_i}_{\vb*r_{i'}\vb*r_i}(\tau_{i'},\tau_i)$.

% =====================================================================
\section{Diagram rules}
\label{sec:diagrams}

\subsection{Labelled diagrams}
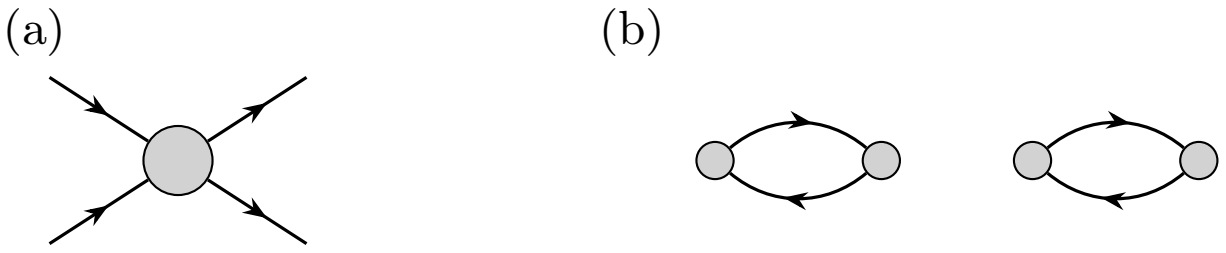
\begin{figure}[t]
    \centering
    % Both panels have their baseline on the diagram's axis, y = 0.
    \begin{tikzpicture}[baseline={(0,0)}]
        \node[font=\small] at (-0.95,0.85) {(a)};
        \node[vert,minimum size=13pt] (v) at (0,0) {};
        \draw[hop] (-0.85,0.55) -- (v);
        \draw[hop] (-0.85,-0.55) -- (v);
        \draw[hop] (v) -- (0.85,0.55);
        \draw[hop] (v) -- (0.85,-0.55);
    \end{tikzpicture}
    \hspace{1.6cm}
    % (b) Disconnected diagram: two copies of the bubble.
    \begin{tikzpicture}[baseline={(0,0)}]
        \node[font=\small] at (-0.55,0.85) {(b)};
        \node[vert] (p1) at (0,0) {};
        \node[vert] (p2) at (1.1,0) {};
        \draw[hop] (p1) to[bend left=40] (p2);
        \draw[hop] (p2) to[bend left=40] (p1);
        \node[vert] (q1) at (2.1,0) {};
        \node[vert] (q2) at (3.2,0) {};
        \draw[hop] (q1) to[bend left=40] (q2);
        \draw[hop] (q2) to[bend left=40] (q1);
        \path (0,-0.55);
    \end{tikzpicture}
    \caption{(a) A vertex: the atomic cumulant $C^{\mathrm{at}}_2$, with two incoming and two outgoing lines. (b) A disconnected diagram $D$ of $Z[K]$, made of two copies of the bubble $C$. Exchanging the two copies leaves $D$ invariant, so that $g_D = 2!\, g_C^2 = 8$ and $w(D) = w(C)^2/2!$, as in Eq.~\eqref{eq:weight_factorization}.}
    \label{fig:diagrams}
\end{figure}

The terms appearing in Eq.~\eqref{eq:dyson_series_cumulants} can be represented graphically as \emph{labelled diagrams}. A labelled diagram is a partition $\mathcal P$ of the labels; the blocks of the partition are represented by the vertices of the diagram [Fig.~\ref{fig:diagrams}(a)] and the pairs $(i, i')$ are represented by the lines of the diagram. The \emph{weight} of a labelled diagram with $n$ lines is defined as 
\begin{equation}
    \begin{gathered}
    w(\mathcal P) = \frac{(-1)^n}{n!} \int \din{x} \din{x'} F_{\mathcal P}(x,x'), \\
    F_{\mathcal P}(x,x') = \epsilon(\mathcal P) \mathcal{K}(x',x) \prod_{B \in \mathcal P} C^0(x(B) \mid x'(B)).
    \end{gathered}
    \label{eq:labelled_weight}
\end{equation}
The partition function in the presence of sources is a sum over these weights $Z[K]/Z_0 = \sum_{n=0}^\infty \sum_{\mathcal P \in \Pi_n} w(\mathcal P)$.

A labelled diagram with $n$ lines and $V$ vertices can be represented by its $V \times V$ \emph{adjacency matrix} $\vb A(\mathcal P)$ whose element $A_{vv'}$ is the number of lines from vertex $v$ to vertex $v'$. 

\subsection{Relabelling, symmetry factors, linked clusters}
Let $s \in \mathcal S_n$ be a permutation of the lines. It acts on the labels as $i \mapsto s(i)$, $i' \mapsto s(i)'$, on a partition as $s\cdot\mathcal P = \{s(B) : B \in \mathcal P\}$, and on a configuration through the left action $(s \cdot x)_i = x_{s^{-1}(i)}$, $(s \cdot x')_{i'} = x_{s^{-1}(i)'}$. Relabelling the lines of a diagram amounts to relabelling the arguments of its integrand,
\begin{equation}
    F_{s \cdot \mathcal P}(x,x') = F_{\mathcal P}(s^{-1} \cdot x, s^{-1} \cdot x'),
    \label{eq:relabelling}
\end{equation}
and therefore leaves its weight unchanged, $w(s \cdot \mathcal P) = w(\mathcal P)$.
Indeed, relabelling only renames the integration variables. The sign $\epsilon(\mathcal P)$ and the cumulants depend on the order in which the labels of each block are written, but their product does not (the complete proof is given in App.~\ref{app:faa_di_bruno}).

This suggests a redundancy in using labelled diagrams. We define an \emph{unlabelled diagram} $D$ as the orbit of a labelled representative $\mathcal P_D$ under the action of the symmetric group: $D = \{s \cdot \mathcal P_D : s \in \mathcal S_n\}$. By Eq.~\eqref{eq:relabelling}, all the labelled diagrams of an orbit have the same weight. The permutations that leave the representative invariant form its stabilizer $G(D) = \{s \in \mathcal S_n : s \cdot \mathcal P_D = \mathcal P_D\}$, whose size is the \emph{symmetry factor} of $D$ 
\begin{equation}
    g_D = |G(D)| = |\Aut(D)| \prod_{v,w} A_{vw}!,
    \label{eq:symmetry_factor}
\end{equation}
where $\Aut(D)$ is the group of permutations $\pi$ of the $V$ vertices that leave the adjacency matrix invariant, $A_{\pi(v)\pi(w)} = A_{vw}$. A permutation $s \in G(D)$ of the $n$ lines maps blocks to blocks, and hence induces such a $\pi$. Conversely, every $\pi \in \Aut(D)$ is induced by exactly $\prod_{v,w} A_{vw}!$ permutations of the lines, which differ by exchanging the $A_{vw}$ parallel lines from $v$ to $w$. This gives Eq.~\eqref{eq:symmetry_factor}. The series for $Z[K]$ as a sum over labelled diagrams is recast as a sum over unlabelled diagrams. We denote by $\mathcal D_n$ the set of unlabelled diagrams with $n$ lines, i.e., the set of the orbits of $\Pi_n$ under $\mathcal S_n$, so that each $D \in \mathcal D_n$ is one orbit, and by $\mathcal D = \bigcup_n \mathcal D_n$ the set of all unlabelled diagrams. Then
\begin{equation}
    \begin{gathered}
    \frac{Z[K]}{Z_0} = \sum_{n=0}^\infty \sum_{D \in \mathcal D_n} w(D), \\
    w(D) = \frac{(-1)^n}{g_D} \int \din{x} \din{x'} F_{\mathcal P_D}(x,x').
    \end{gathered}
\end{equation}
To obtain this form, we grouped the partitions $\mathcal P$ into orbits. By the orbit-stabilizer theorem, the orbit $D$ contains $n!/g_D$ distinct labelled diagrams, each of weight $w(\mathcal P_D)$; the factor $n!$ cancels the $1/n!$ of Eq.~\eqref{eq:labelled_weight} and leaves $1/g_D$.

Let us now denote by $\mathcal D_{\mathrm c}$ the set of connected unlabelled diagrams. Each unlabelled diagram $D$ can be decomposed into a set of connected diagrams~\cite{faris2010combinatorics}, with each distinct connected diagram $C$ appearing $n_C(D)$ times [Fig.~\ref{fig:diagrams}(b)]. Since each line belongs to a unique connected component, each integral factorizes over the connected components. The weight of $D \in \mathcal D$ is therefore given by
\begin{equation}
    w(D) = \prod_{C \in \mathcal D_{\mathrm c}} \frac{w(C)^{n_C(D)}}{n_C(D)!},
    \label{eq:weight_factorization}
\end{equation}
where the factor $1/n_C(D)!$ comes from the symmetry factor, $g_D = \prod_C n_C(D)! \, g_C^{n_C(D)}$: the permutations that exchange identical components leave $D$ invariant. A diagram is fixed by its values of $n_C$, so the sum over all the diagrams is a sum over all the families $\{n_C\}$, and Eq.~\eqref{eq:weight_factorization} sums to $Z[K]/Z_0 = \exp[\sum_{C} w(C)]$. The logarithm of the partition function is therefore a sum over connected diagrams only, which is the linked-cluster theorem
\begin{equation}
    \ln Z[K] = \ln Z_0 + \sum_{C \in \mathcal D_{\mathrm c}} w(C).
    \label{eq:linked_cluster}
\end{equation}

It remains to evaluate the weight of a connected diagram. Since $\Hop_0$ is a sum of single-site Hamiltonians, $\ln M$ is a sum of single-site functionals, and the cumulants are \emph{local}: $C^0(x(B) \mid x'(B))$ vanishes unless all the labels of $B$ sit on the same site, and it is then the cumulant $C^{\mathrm{at}}$ of a single atom. A vertex corresponds therefore to an atom on a lattice site, and a line is a fermion moving from one atom to another. We number the vertices of $D$ as $v = 1, \dots, V$, and denote by $v(i)$ and $v(i')$ the vertices that hold the labels $i$ and $i'$, so that line $i$ runs from $v(i)$ to $v(i')$. The $2n$ site sums of $\int \din{x} \din{x'}$ collapse to one sum per vertex, and
\begin{equation}
    \begin{gathered}
    w(D) = \frac{s_D}{g_D} \sum_{\vb*r_1, \dots, \vb*r_V} \sum_{\sigma_1, \dots, \sigma_n} \int_{[0,\beta]^{2n}} \prod_{i=1}^n \din{\tau_i} \din{\tau_{i'}} \\
    \times \prod_{i=1}^n K^{\sigma_i}_{\vb*r_{v(i')} \vb*r_{v(i)}}(\tau_{i'}, \tau_i) \prod_{v=1}^V C^{\mathrm{at}}(x(v) \mid x'(v)).
    \end{gathered}
    \label{eq:weight_locality}
\end{equation}
Each line $i$ carries a spin $\sigma_i$, a time at each of its ends and a source $K$ between the sites of its two vertices. Each vertex $v$ carries a site $\vb*r_v$ and the atomic cumulant of the times and spins $x(v)$, $x'(v)$ of its outgoing and incoming lines. The site sums are free: each runs over the whole lattice, and different vertices may coincide with the same site. The \emph{sign} of the diagram is $s_D = (-1)^n \epsilon(\mathcal P_D) = (-1)^L$, where $L$ is the number of cycles of the pairing of $\mathcal P_D$. Followed along the lines, a cycle is a closed fermion loop. The loops must be counted with the labels of each vertex in the same order as in its cumulant.

\subsection{Grand potential}
The grand potential $\Omega = -\beta^{-1} \ln Z$ is obtained by setting $J = 0$ in Eq.~\eqref{eq:linked_cluster}, that is $K^\sigma_{\vb*r\vb*r'}(\tau,\tau') = t_{\vb*r\vb*r'} \delta(\tau - \tau')$. Equation~\eqref{eq:weight_locality} then simplifies in three ways. First, since $t_{\vb*r\vb*r} = 0$, only the diagrams without self-loops contribute and there is no diagram with $n = 1$. Second, the $\delta(\tau_{i'} - \tau_i)$ of line $i$ removes the integral over $\tau_{i'}$, so that each line carries a single time $\tau_i$. Third, the hopping depends on the sites only and the atomic cumulants on the times and spins only, so that the site sums factor out of the time integrals:
\begin{equation}
    \begin{gathered}
    w(D) \big|_{J=0} = \frac{s_D}{g_D} \biggl[ \sum_{\{\vb*r_v\}} \prod_{i=1}^n t_{\vb*r_{v(i')} \vb*r_{v(i)}} \biggr] \int_{[0,\beta]^n} \din^n{\vb*\tau} \Phi_D(\vb*\tau), \\
    \Phi_D(\vb*\tau) = \sum_{\sigma_1, \dots, \sigma_n} \prod_{v=1}^V C^{\mathrm{at}}(x(v) \mid x'(v)) \Big|_{\tau_{i'} = \tau_i},
    \end{gathered}
    \label{eq:weight_vacuum}
\end{equation}
where $\vb*\tau = (\tau_1, \dots, \tau_n)$ are the times of the lines and $\{\vb*r_v\} = \vb*r_1, \dots, \vb*r_V$ the sites of the vertices.

For a nearest-neighbor hopping $t_{\vb*r\vb*r'} = -t$, a term of the site sum vanishes unless the two ends of every line sit on nearest neighbors, and it is then $(-t)^n$. We define the \emph{free multiplicity} $m_D$ of a connected diagram as the number of maps from its vertices to the lattice that send a given vertex to the origin and the two ends of every line to nearest neighbors; different vertices may be sent to the same site. On a periodic lattice of $N_{\mathrm s}$ sites that is larger than $n$ in every direction, the lines tie every vertex to the given one within $n$ steps, so that no path wraps around the lattice, and the position of the given vertex gives a factor $N_{\mathrm s}$:
\begin{equation}
    \sum_{\{\vb*r_v\}} \prod_{i=1}^n t_{\vb*r_{v(i')} \vb*r_{v(i)}} = N_{\mathrm s} (-t)^n m_D.
    \label{eq:free_multiplicity}
\end{equation}
On a bipartite lattice such as the square lattice, $m_D = 0$ for odd $n$, because the lines of the diagram form closed paths, which have an even length; hence $(-t)^n = t^n$.

With $Z_0 = Z_{\mathrm{at}}^{N_{\mathrm s}}$ and $\Omega_{\mathrm{at}} = -\beta^{-1} \ln Z_{\mathrm{at}}$, Eq.~\eqref{eq:linked_cluster} gives the grand potential per site as a power series in the hopping,
\begin{equation}
    \begin{gathered}
    \frac{\Omega}{N_{\mathrm s}} = \Omega_{\mathrm{at}} - \frac{1}{\beta} \sum_{n \geq 2} (-t)^n \sum_{D \in \mathcal D_{\mathrm c, n}} w_D, \\
    w_D = \frac{s_D m_D}{g_D} \int_{[0,\beta]^n} \din^n{\vb*\tau} \Phi_D(\vb*\tau),
    \end{gathered}
    \label{eq:grand_potential_series}
\end{equation}
where $\mathcal D_{\mathrm c, n}$ is the set of connected diagrams with $n$ lines and no self-loop. The coefficients $w_D$ do not depend on the size of the system: the thermodynamic limit is taken order by order, without extrapolation.

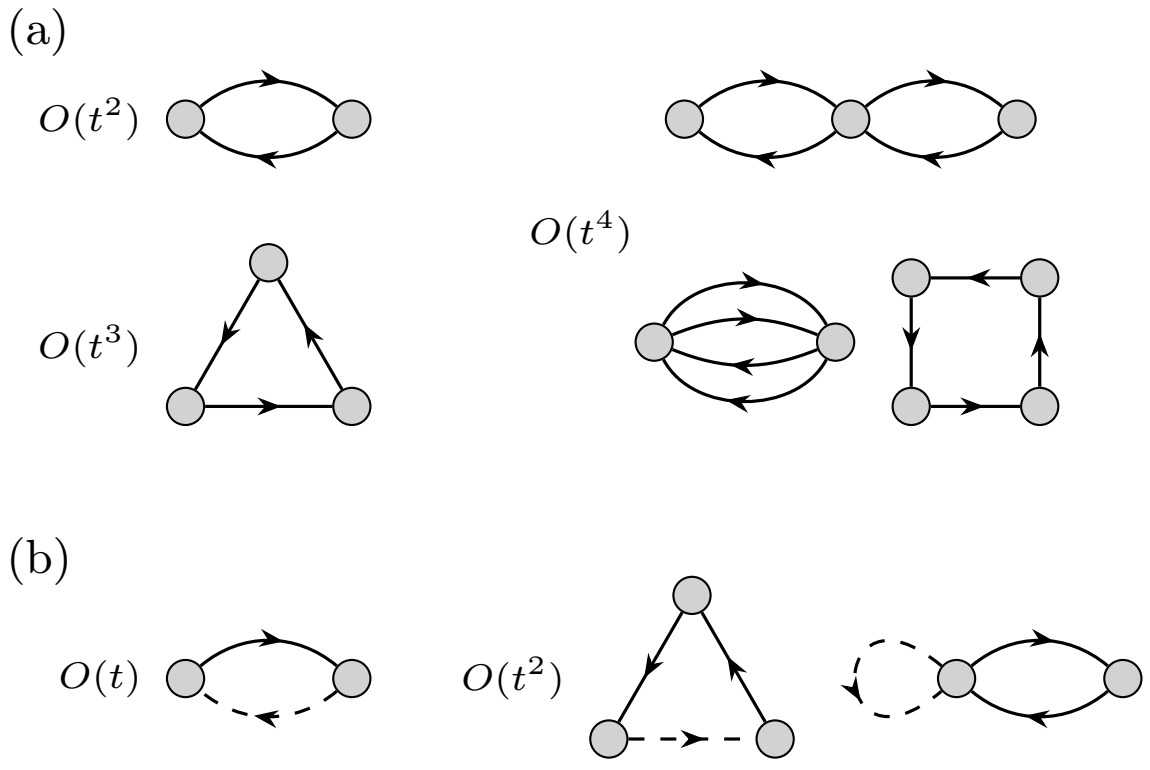
\begin{figure}[t]
    \centering
    % (a) Vacuum diagrams of Omega. Left column: O(t^2), O(t^3);
    % right column: the three O(t^4) diagrams.
    \begin{tikzpicture}[baseline=(current bounding box.north)]
        \node[font=\small,anchor=north west] at (-1.3,2.75) {(a)};
        % O(t^2): bubble
        \node[lbl,anchor=east] at (-0.25,1.9) {$O(t^2)$};
        \node[vert] (a1) at (0,1.9) {};
        \node[vert] (a2) at (1.1,1.9) {};
        \draw[hop] (a1) to[bend left=40] (a2);
        \draw[hop] (a2) to[bend left=40] (a1);
        % O(t^3): triangle
        \node[lbl,anchor=east] at (-0.25,0.4) {$O(t^3)$};
        \node[vert] (b1) at (0,0) {};
        \node[vert] (b2) at (1.1,0) {};
        \node[vert] (b3) at (0.55,0.95) {};
        \draw[hop] (b1) -- (b2);
        \draw[hop] (b2) -- (b3);
        \draw[hop] (b3) -- (b1);
        % O(t^4)
        \node[lbl,anchor=east] at (3.0,1.15) {$O(t^4)$};
        % first row: chain of two bubbles
        \node[vert] (c1) at (3.3,1.9) {};
        \node[vert] (c2) at (4.4,1.9) {};
        \node[vert] (c3) at (5.5,1.9) {};
        \draw[hop] (c1) to[bend left=40] (c2);
        \draw[hop] (c2) to[bend left=40] (c1);
        \draw[hop] (c2) to[bend left=40] (c3);
        \draw[hop] (c3) to[bend left=40] (c2);
        % second row: double bubble and square
        \node[vert] (d1) at (3.1,0.425) {};
        \node[vert] (d2) at (4.3,0.425) {};
        \draw[hop] (d1) to[bend left=22] (d2);
        \draw[hop] (d1) to[bend left=62] (d2);
        \draw[hop] (d2) to[bend left=22] (d1);
        \draw[hop] (d2) to[bend left=62] (d1);
        \node[vert] (e1) at (4.8,0) {};
        \node[vert] (e2) at (5.65,0) {};
        \node[vert] (e3) at (5.65,0.85) {};
        \node[vert] (e4) at (4.8,0.85) {};
        \draw[hop] (e1) -- (e2);
        \draw[hop] (e2) -- (e3);
        \draw[hop] (e3) -- (e4);
        \draw[hop] (e4) -- (e1);

        % (b) Green's function diagrams of orders t and t^2; external line dashed.
        \begin{scope}[yshift=-2.2cm]
        \node[font=\small,anchor=north west] at (-1.3,1.45) {(b)};
        % O(t)
        \node[lbl,anchor=east] at (-0.25,0.4) {$O(t)$};
        \node[vert] (f1) at (0,0.4) {};
        \node[vert] (f2) at (1.1,0.4) {};
        \draw[hop] (f1) to[bend left=40] (f2);
        \draw[ext] (f2) to[bend left=40] (f1);
        % O(t^2): triangle with an external line
        \node[lbl,anchor=east] at (2.55,0.4) {$O(t^2)$};
        \node[vert] (g1) at (2.8,0) {};
        \node[vert] (g2) at (3.9,0) {};
        \node[vert] (g3) at (3.35,0.95) {};
        \draw[ext] (g1) -- (g2);
        \draw[hop] (g2) -- (g3);
        \draw[hop] (g3) -- (g1);
        % O(t^2): bubble with an external self-loop
        \node[vert] (h1) at (5.1,0.4) {};
        \node[vert] (h2) at (6.2,0.4) {};
        \draw[hop] (h1) to[bend left=40] (h2);
        \draw[hop] (h2) to[bend left=40] (h1);
        \draw[ext] (h1.140) .. controls +(140:1.0) and +(220:1.0) .. (h1.220);
        \end{scope}
    \end{tikzpicture}
    \caption{Connected diagrams of the lowest orders. (a) Grand potential: the bubble at order $t^2$, the triangle at order $t^3$ (it vanishes on a bipartite lattice, $m_D = 0$), and the three diagrams at order $t^4$. (b) Green's function at orders $t$ and $t^2$; the external line is dashed.}
    \label{fig:low_order_diagrams}
\end{figure}

\subsection{Green's function}
\label{sec:green_function}
By Eq.~\eqref{eq:green_function_derivative} and the linked-cluster theorem~\eqref{eq:linked_cluster}, the Green's function is minus the derivative of the weights $w(C)$ of the connected diagrams. In Eq.~\eqref{eq:weight_locality}, $J$ enters only through the sources of the lines, and the source $K_\ell$ of line $\ell$ gives
\begin{equation}
    \fdv{K_\ell}{J^\sigma_{\vb 0\vb*r}(0,\tau)} = \delta_{\sigma_\ell \sigma} \, \delta_{\vb*r_{v(\ell')}, \vb 0} \, \delta_{\vb*r_{v(\ell)}, \vb*r} \, \delta(\tau_{\ell'}) \, \delta(\tau_\ell - \tau).
    \label{eq:source_derivative}
\end{equation}
The derivative of $w(C)$ is therefore a sum over the lines of $C$. In the term of line $\ell$, this line is \emph{marked}: it loses its source, carries the spin $\sigma$, and runs from the site $\vb*r$ at time $\tau$ to the origin at time $0$. At $J = 0$, the other lines carry a factor $-t$ and a single time each, as for the grand potential. None of them is a self-loop, whereas the marked line may be one. The order $t^n$ thus comes from the diagrams $C$ with $n + 1$ lines.

By Eq.~\eqref{eq:relabelling}, two marked lines that are exchanged by a symmetry of $C$ give the same term. The symmetry group $G(C)$ splits the lines into orbits, and the orbit of $\ell$ contains $g_C / |G_\ell(C)|$ lines, where $G_\ell(C)$ is the subgroup of $G(C)$ that leaves $\ell$ in place. The factor $1/g_C$ times the sum over the lines is therefore a sum over the orbits, with the factor $1/|G_\ell(C)|$. A diagram $C$ with one orbit of marked lines is a \emph{diagram with an external line} $D$. The marked line gets the label $0$, the $n$ other lines are \emph{internal}, and relabellings permute the internal lines only, so that the symmetry group of $D$ is $G_\ell(C)$ and $g_D = |G_\ell(C)|$. Every such $D$ arises exactly once, from the diagram $C$ obtained by forgetting the mark. Hence
\begin{equation}
    \begin{gathered}
    G_\sigma(\vb*r,\tau) = \sum_{n \geq 0} (-t)^n \sum_{D \in \mathcal D_{\mathrm{ext}, n}} w_D(\vb*r,\tau), \\
    w_D(\vb*r,\tau) = \frac{s_D m_D(\vb*r)}{g_D} \int_{[0,\beta]^n} \din{\tau_1} \cdots \din{\tau_n} \, \Phi_D(\vb*\tau) \big|_{\tau_0 = \tau},
    \end{gathered}
    \label{eq:green_function_series}
\end{equation}

where $\mathcal D_{\mathrm{ext}, n}$ is the set of connected diagrams with an external line and $n$ internal lines, none of which is a self-loop, and $\Phi_D$ is the integrand of Eq.~\eqref{eq:weight_vacuum}, summed over the spins of the internal lines, with $\tau_{0'} = 0$ and $\sigma_0 = \sigma$. As in Eq.~\eqref{eq:weight_vacuum}, its argument $\vb*\tau = (\tau_0, \tau_1, \dots, \tau_n)$ collects the times of all the lines, here $n + 1$ of them: the time $\tau_0$ of the external line is set to $\tau$, and only the times of the internal lines are integrated. The rules differ from those of the grand potential in three ways. The sign is $s_D = (-1)^n \epsilon(\mathcal P_D) = (-1)^L$, with $\epsilon(\mathcal P_D)$ the sign of the pairing of all the $n + 1$ lines: it includes the minus sign of Eq.~\eqref{eq:green_function_derivative}, and $L$ counts the closed fermion loops, the cycles of the pairing that do not contain line $0$. The multiplicity $m_D(\vb*r)$ is the number of maps from the vertices to the lattice that send $v(0')$ to the origin, $v(0)$ to $\vb*r$ and the two ends of every internal line to nearest neighbors. The symmetry factor $g_D$ is that of Eq.~\eqref{eq:symmetry_factor}, restricted to the internal lines and to the automorphisms that leave $v(0)$ and $v(0')$ in place.

Since $\ln Z$ is differentiated, only connected diagrams appear and the coefficients do not depend on the size of the system. At order zero, the only diagram is a single vertex with the external line as a self-loop, $w_D = \delta_{\vb*r, \vb 0} C^{\mathrm{at}}_1$, which is the Green's function of the atom. The diagrams of orders $t$ and $t^2$ are shown in Fig.~\ref{fig:low_order_diagrams}(b).

Only the multiplicity depends on $\vb*r$. The momentum-resolved Green's function $G_\sigma(\vb*k, \tau) = \sum_{\vb*r} e^{-\ii\vb*k\cdot\vb*r} G_\sigma(\vb*r, \tau)$ is therefore given by the same weights, with $m_D(\vb*r)$ replaced by $m_D(\vb*k) = \sum_{\vb*r} e^{-\ii\vb*k\cdot\vb*r} m_D(\vb*r)$, the sum of $e^{-\ii\vb*k\cdot\vb*r}$ over the embeddings of $D$, where $\vb*r$ is the site of $v(0)$. It is a trigonometric polynomial in $\vb*k$, obtained at every point of the Brillouin zone without a finite-size grid, and the local Green's function is its average over the zone.

% =====================================================================
\section{Time integrals in closed form}
\label{sec:time_integrals}

\subsection{Analytic structure of a diagram}
\label{sec:analytic_structure}
On each ordering of its times, the integrand $\Phi_D$ of a diagram is a finite sum of exponentials whose exponents are integer multiples of $U$, with coefficients that are integer polynomials in three Boltzmann weights of the atom. 

The integrand $\Phi_D$ is a spin sum of products of atomic cumulants, one for each vertex [Eq.~\eqref{eq:weight_vacuum}], whose expression changes from one ordering of the times to the next. The hyperplanes $\tau_k = \tau_\ell$ cut the cube $[0,\beta]^n$ into $n!$ \emph{simplices} $R_s = \{\beta > \tau_{s(1)} > \cdots > \tau_{s(n)} > 0\}$, $s \in \mathcal S_n$, on which line $s(k)$ has the $k$-th largest time. The ordered times $u_k = \tau_{s(k)}$, that is $\vb*\tau = s \cdot \vb*u$, have unit Jacobian and map every $R_s$ onto the standard simplex $R_e = \{\beta > u_1 > \cdots > u_n > 0\}$.

At $J = 0$, no line is a self-loop, so a vertex holds at most one end of each line and its times are distinct. On an ordering of these times, an atomic Green's function is a sum of at most two exponentials, one for each chain of atomic states that the operators can follow. The cumulant, which is a polynomial in such functions, inherits this form (App.~\ref{app:cumulant_simplex}). On $R_s$,
\begin{equation}
    C^{\mathrm{at}}(x(v) \mid x'(v)) = e^{\mu \sum_a \eta_a \tau_a} \sum_{\vb*\kappa_v} A^s_v(\vb*\kappa_v, \vb*\rho) e^{U \sum_a \kappa_a \tau_a},
    \label{eq:vertex_simplex}
\end{equation}
where $a$ runs over the labels of $v$, $\eta_a = +1$ for an unprimed label (annihilation) and $-1$ for a primed one (creation), and $\kappa_a \in \{0, -\eta_a\}$ is the change of double occupancy caused by the operator of label $a$. Each term of the sum corresponds to one chain of atomic states, i.e., to one start state (App.~\ref{app:cumulant_simplex}), and the \emph{occupancy vector} $\vb*\kappa_v = (\kappa_a)_{a \in v}$ collects the changes of double occupancy along that chain. Since the trace returns to its start state, these changes cancel: $\sum_{a \in v} \kappa_a = 0$. For a vertex with $m_v$ incoming and $m_v$ outgoing lines, the coefficient $A^s_v(\vb*\kappa_v, \vb*\rho)$ is a homogeneous polynomial of degree $m_v$, with integer coefficients, in the \emph{atomic weights}
\begin{equation}
    \rho_0 = \frac{1}{Z_{\mathrm{at}}}, \quad \rho_1 = \frac{e^{\beta\mu}}{Z_{\mathrm{at}}}, \quad \rho_2 = \frac{e^{\beta(2\mu - U)}}{Z_{\mathrm{at}}}.
    \label{eq:seeds}
\end{equation}
They are the Boltzmann weights of the empty, singly occupied (one spin) and doubly occupied atom, with $\rho_0 + 2\rho_1 + \rho_2 = 1$, collected in $\vb*\rho = (\rho_0, \rho_1, \rho_2)$. The coefficient $A^s_v(\vb*\kappa_v, \vb*\rho)$ depends on the order that $s$ induces on the times of $v$ and on their spins, but not on the times themselves.

To multiply the vertices, we index the occupancy vectors by position in time order: on $R_s$, $\vb*\kappa_v \in \mathbb Z^n$ has the entry $\kappa_a$ at the position of the line whose end $a$ sits at $v$, and $0$ at the positions of the lines that do not touch $v$, so that the exponent of the vertex is $U \vb*\kappa_v \cdot \vb*u$. Each line then collects the factors of its two ends, which sit at the same time. One end annihilates and the other creates, so $\mu$ cancels, and the exponents add. Grouping the terms by the total occupancy vector $\vb*\kappa \equiv \sum_v \vb*\kappa_v$ gives
\begin{equation}
    \begin{gathered}
    \Phi_D(s \cdot \vb*u) = e^{\mu u_j} \sum_{\vb*\kappa} A^s_D(\vb*\kappa, \vb*\rho) \, e^{U \vb*\kappa \cdot \vb*u}, \qquad \vb*u \in R_e, \\
    A^s_D(\vb*\kappa, \vb*\rho) \equiv \sum_{\vb*\sigma} \, \sum_{\vb*\kappa_v |\sum_v \vb*\kappa_v = \vb*\kappa} \, \prod_{v=1}^{V} A^s_v(\vb*\kappa_v, \vb*\rho),
    \end{gathered}
    \label{eq:diagram_simplex}
\end{equation}
where $\vb*\sigma$ are the spins of the (internal) lines, and the factor $e^{\mu u_j}$ is present only for a diagram with an external line. For a vacuum diagram, the annihilation end of a line contributes $0$ or $-1$ to its entry and the creation end $0$ or $+1$, so that $\kappa_k \in \{-1, 0, 1\}$, and $\sum_k \kappa_k = 0$ because every vertex occupancy vector sums to zero. Every line has one annihilation end, so $\sum_v m_v = n$, and $A^s_D(\vb*\kappa, \vb*\rho)$ is a homogeneous polynomial of degree $n$ in the atomic weights, with integer coefficients.

With an external line, the $n + 1$ times $\tau_0 = \tau, \tau_1, \ldots, \tau_n$ are ordered by $s \in \mathcal S_{n+1}$, and $\vb*u$ has $n + 1$ components. The creation end of line $0$ sits at $\tau_{0'} = 0$, below all of them, so the times of every vertex are still distinct and ordered, even when line $0$ is a self-loop. On line $0$, $\mu$ does not cancel: its two ends leave $e^{\mu\tau} = e^{\mu u_j}$, with $j = s^{-1}(0)$ the position of $\tau$. The end at time $0$ drops out of the exponent, so that $\kappa_j \in \{-1, 0\}$, $\sum_k \kappa_k \in \{-1, 0\}$, and the coefficients have degree $n + 1$.

As an example, the bubble of Fig.~\ref{fig:low_order_diagrams}(a) has two vertices with one incoming and one outgoing line each, and both lines carry the same spin. On $R_e$, where $\tau_1 > \tau_2$, Eq.~\eqref{eq:vertex_simplex} gives the two vertices $-e^{\mu(u_1 - u_2)} [\rho_0 + \rho_1 e^{-U(u_1 - u_2)}]$ and $e^{-\mu(u_1 - u_2)} [\rho_1 + \rho_2 e^{U(u_1 - u_2)}]$, so that
\begin{equation}
    \begin{split}
        \Phi_D(\vb*u) = -2 \bigl[ \rho_1^2 e^{-U(u_1 - u_2)} + \rho_1(\rho_0 + \rho_2) \\
        + \rho_0\rho_2 e^{U(u_1 - u_2)} \bigr],
    \end{split}
    \label{eq:bubble_simplex}
\end{equation}
with the occupancy vectors $(-1, 1)$, $(0, 0)$ and $(1, -1)$. The factor $2$ is the spin sum. Vertex 1 contributes $\vb*\kappa_1 = (0,0)$ with weight $\rho_0$ or $\vb*\kappa_1 = (-1,1)$ with weight $\rho_1$, and vertex 2 contributes $\vb*\kappa_2 = (0,0)$ with weight $\rho_1$ or $\vb*\kappa_2 = (1,-1)$ with weight $\rho_2$. The exponents add, so that the total $\vb*\kappa = \vb*\kappa_1 + \vb*\kappa_2$ takes the values $(-1,1)$, $(1,-1)$ and $(0,0)$. The last one arises in two ways, $(0,0)+(0,0)$ and $(-1,1)+(1,-1)$, whose weights $\rho_0\rho_1$ and $\rho_1\rho_2$ add up to $\rho_1(\rho_0+\rho_2)$.

\subsection{Sum over time orderings}
\label{sec:time_orderings}
Summed over the orderings of its times, the weight of a diagram becomes a sum over occupancy vectors. Each term of the sum is an integer polynomial in the atomic weights times one \emph{simplex integral},
\begin{equation}
    I_n(\beta, \vb*a) = \int_{R_e} \din^n{\vb*u} \, e^{\vb*a \cdot \vb*u}, \qquad \vb*a \in \mathbb C^n.
    \label{eq:simplex_integral_definition}
\end{equation}
The simplices $R_s$ cover the cube $[0,\beta]^n$, up to boundaries of zero measure. On each of them, we change to the ordered times, insert Eq.~\eqref{eq:diagram_simplex} and exchange the sums over $s$ and $\vb*\kappa$. With an external line, the frequency representation of the Green's function, $G_\sigma(\vb*r,\ii \omega_\nu) = \int_0^\beta \din{\tau} e^{\ii \omega_\nu \tau} G_\sigma(\vb*r,\tau)$, makes $\tau$ one more integrated time, and its factor $e^{\ii\omega_\nu\tau} = e^{\ii\omega_\nu u_j}$ joins $e^{\mu u_j}$. Hence
\begin{equation}
    \begin{aligned}
    w_D &= \frac{s_D m_D}{g_D} \sum_{\vb*\kappa} \biggl[ \sum_{s \in \mathcal S_n} A^s_D(\vb*\kappa, \vb*\rho) \biggr] I_n(\beta, U\vb*\kappa), \\
    w_D(\vb*r, \ii\omega_\nu) &= \frac{s_D m_D(\vb*r)}{g_D} \sum_{\vb*\kappa, j} \biggl[ \sum_{s^{-1}(0) = j} A^s_D(\vb*\kappa, \vb*\rho) \biggr] \\
    &\quad \times I_{n+1}\bigl(\beta, U\vb*\kappa + (\ii\omega_\nu + \mu) \vb e_j\bigr),
    \end{aligned}
    \label{eq:diagram_orderings}
\end{equation}
where, in the second line, $s \in \mathcal S_{n+1}$, $\vb*\kappa \in \mathbb Z^{n+1}$ and $\vb e_j$ is the unit vector at position $j$.

The ordering enters only through the coefficients $A^s_D$, whose sum is integer arithmetic on polynomials, and the integral depends only on the occupancy vector. A vacuum diagram of order $n$ has $n!$ orderings but at most $3^{n-1}$ occupancy vectors, since $\kappa_k \in \{-1, 0, 1\}$ and $\kappa_n$ is fixed by the others. Different diagrams of the same expansion order may share occupancy vectors. Therefore, each integral is computed once and serves all the orderings and diagrams that produce it (Sec.~\ref{sec:simplex_integral}).

In practice, the sum over orderings is shortened further. A symmetry of $D$ maps an ordering to another one with the same coefficients, and for a vacuum diagram, one line can be pinned at time $0$, which removes one integral. The weight keeps the form of Eq.~\eqref{eq:diagram_orderings}, a sum over occupancy vectors of simplex integrals, with fewer orderings.

As an example, the bubble of Fig.~\ref{fig:low_order_diagrams}(a) has two orderings, $\tau_1 > \tau_2$ and $\tau_2 > \tau_1$, which give the same coefficients $A^s_D$ because exchanging the two lines is a symmetry. With $s_D = -1$, $m_D = 4$ and $g_D = 2$, the weight is
\begin{equation}
    \begin{split}
    w_{\mathrm{bubble}} = 8 \bigl[ & \rho_1^2 I_2(\beta, U(-1,1)) + \rho_1(\rho_0+\rho_2) I_2(\beta, \vb 0) \\
    & + \rho_0 \rho_2 I_2(\beta, U(1,-1)) \bigr].
    \end{split}
    \label{eq:bubble_orderings}
\end{equation}

\subsection{The simplex integral}
\label{sec:simplex_integral}
We now evaluate the simplex integral of Eq.~\eqref{eq:simplex_integral_definition} in closed form. Its exponent couples all the ordered times, but it decouples in their differences: $y_0 = \beta - u_1$, $y_k = u_k - u_{k+1}$ for $0 < k < n$, and $y_n = u_n$. This change of variables has unit Jacobian and maps $R_e$ onto the set of $n + 1$ positive $y_k$ that add up to $\beta$. Since $u_k = y_k + \cdots + y_n$,
\begin{equation}
    \vb*a \cdot \vb*u = \sum_{k=0}^n \lambda_k y_k, \qquad \lambda_k = a_1 + \cdots + a_k,
    \label{eq:nodes}
\end{equation}
with $\lambda_0 = 0$. In the variables $y_k$, $I_n$ is the $(n{+}1)$-fold convolution of the exponentials $e^{\lambda_k y}$, evaluated at $\beta$, so that its Laplace transform in $\beta$ is $\prod_k 1/(z - \lambda_k)$, see App.~\ref{app:simplex_contour}. Inverting it gives:
\begin{equation}
    I_n(\beta, \vb*a) = \oint_{\mathcal C} \frac{\din{z}}{2\pi \ii} \, \frac{e^{\beta z}}{\prod_{k=0}^n (z - \lambda_k)},
    \label{eq:simplex_integral_contour}
\end{equation}
where the contour $\mathcal C$ encircles all the $\lambda_k$ counterclockwise. The partial sums $\lambda_k$ are the poles of the integrand, and Eq.~\eqref{eq:simplex_integral_contour} is the divided difference of $e^{\beta z}$ at these points. We call them the \emph{nodes} of the integral, as for a divided difference~\cite{kalev2021integral}, to distinguish them from the poles of the Green's function in frequency (Sec.~\ref{sec:real_frequency}).

The integrand of Eq.~\eqref{eq:simplex_integral_contour} is symmetric in the nodes, so $I_n$ depends on $\vb*a$ only through the multiset of its nodes, which different occupancy vectors often share. For instance, with $\vb*a = U\vb*\kappa$, $\vb*\kappa = (1,-1,0)$ and $(0,1,-1)$ both have the nodes $\{0, 0, 0, U\}$, so that each integral is computed once per multiset. For a vacuum diagram, $\vb*a = U\vb*\kappa$, the nodes are $U$ times the integer partial sums of the occupancy vector, and $\lambda_n = U \sum_k \kappa_k = 0 = \lambda_0$, so that $0$ is always a node of multiplicity at least two. The three occupancy vectors of the bubble, Eq.~\eqref{eq:bubble_orderings}, have the nodes $\{0, -U, 0\}$, $\{0, 0, 0\}$ and $\{0, U, 0\}$. 

The residue theorem gives a closed form for the integral, as a sum over the distinct nodes $\lambda \in \Lambda$, of multiplicities $r_\lambda$:
\begin{equation}
    I_n(\beta, \vb*a) = \sum_{\lambda \in \Lambda} e^{\lambda\beta} q_\lambda(\beta),
    \label{eq:simplex_integral_closed_form}
\end{equation}
where $q_\lambda$ is a polynomial in $\beta$. For a node of multiplicity $r_\lambda$, it takes the form
\begin{equation}
    q_\lambda(\beta) = \sum_{k=0}^{r_\lambda -1} \frac{\beta^k}{k!} h_{\lambda, r_\lambda-k-1},
    \label{eq:simplex_integral_answer}
\end{equation}
where $h_{\lambda,j}$ are the Taylor coefficients at $z = \lambda$ of the rest of the integrand, $g_\lambda(z) = \prod_{\lambda' \neq \lambda} (z - \lambda')^{-r_{\lambda'}} = \sum_{j \geq 0} h_{\lambda,j} (z - \lambda)^j$, which follow from a recursion (App.~\ref{app:simplex_contour}).

\subsection{Closed-form coefficients}
\label{sec:closed_form}
We sum Eq.~\eqref{eq:diagram_orderings} over the diagrams of order $n$, group the occupancy vectors by their node multiset $\Lambda$, and rescale $u_k \to u_k/U$, so that $I_n(\beta, U\vb*\kappa) = U^{-n} I_n(\bar\beta, \vb*\kappa)$ with $\bar\beta = \beta U$. This change of variables causes all the nodes to become integers, avoiding the risk of numerical collisions. The grand potential becomes
\begin{equation}
    \begin{gathered}
    \frac{\Omega}{N_{\mathrm{s}}} = \Omega_{\mathrm{at}} -\frac{1}{\beta} \sum_{n \geq 2} \left( -\frac{t}{U} \right)^n \sum_{\Lambda} P_{n,\Lambda}(\vb*\rho) I_{\Lambda}(\bar \beta), \\
    \vb*\rho = (\rho_0, \rho_1, \rho_2), \qquad I_{\Lambda}(\bar \beta) = \sum_{\lambda \in \Lambda} e^{\lambda \bar \beta} q_\lambda(\bar \beta),
    \end{gathered}
    \label{eq:vacuum_coeff_closed_form}
\end{equation}
where $\Lambda$ runs over the multisets of $n+1$ integer nodes with $|\lambda| \leq n/2$, $q_\lambda$ is given by Eq.~\eqref{eq:simplex_integral_answer}, and
\begin{equation}
    P_{n,\Lambda}(\vb*\rho) = \sum_{D \in \mathcal D_{\mathrm c, n}} \frac{s_D m_D}{g_D} \sum_{\vb*\kappa \to \Lambda} \, \sum_{s \in \mathcal S_n} A^s_D(\vb*\kappa, \vb*\rho)
    \label{eq:vacuum_seed_polynomial}
\end{equation}
is a homogeneous polynomial of degree $n$ in the atomic weights, with rational coefficients; $\vb*\kappa \to \Lambda$ denotes the occupancy vectors with node multiset $\Lambda$. Since the nodes are integers, the $h_{\lambda,j}$, and hence the $q_\lambda$, are rational as well. Every order of $\Omega$ is a finite sum of terms like $\rho_0^{p_0}\rho_1^{p_1}\rho_2^{p_2}\,\bar\beta^k e^{\lambda\bar\beta}$ with rational coefficients, exact in $U$, $\beta$ and $\mu$. The polynomials $P_{n,\Lambda}$ are not unique, because $\rho_1^2 = \rho_0\rho_2 e^{\bar\beta}$, but every choice gives the same $\Omega$.

At order $2$, the only diagram is the bubble. The occupancy vectors of Eq.~\eqref{eq:bubble_orderings} have the node multisets $\{0,0,-1\}$, $\{0,0,0\}$ and $\{0,0,1\}$. The second order coefficient for the grand potential is therefore
\begin{equation}
    \begin{split}
    [t^2] \frac{\Omega}{N_{\mathrm{s}}}= -\frac{8}{\beta U^2} \bigl[ & \rho_1^2 (\bar\beta - 1 + e^{-\bar\beta}) + \rho_1(\rho_0 + \rho_2) \tfrac{1}{2}\bar\beta^2 \\
    & + \rho_0\rho_2 (e^{\bar\beta} - \bar\beta - 1) \bigr].
    \end{split}
    \label{eq:bubble_closed_form}
\end{equation}

For the Green's function, the same steps with $\zeta_\nu = (\ii \omega_\nu + \mu)/U$ give
\begin{equation}
    G_\sigma(\vb*r, \ii \omega_\nu) = \frac{1}{U} \sum_{n \geq 0} \left( -\frac{t}{U} \right)^n \sum_{\Lambda} P_{n,\Lambda}(\vb*r, \vb*\rho) I_{\Lambda}(\bar \beta, \zeta_\nu),
    \label{eq:green_coeff_closed_form}
\end{equation}
where $P_{n,\Lambda}(\vb*r, \vb*\rho)$ is the polynomial of Eq.~\eqref{eq:vacuum_seed_polynomial} for the diagrams of $\mathcal D_{\mathrm{ext},n}$, with $m_D(\vb*r)$ and the orderings $s^{-1}(0) = j$ of Eq.~\eqref{eq:diagram_orderings}; it has degree $n+1$. After rescaling, the occupancy vectors are $\vb*\kappa + \zeta_\nu \vb*e_j$, so the $n+2$ nodes split at the position $j$ of the external time. The \emph{head} nodes $\lambda_0, \ldots, \lambda_{j-1}$ are integers, the \emph{tail} nodes $\lambda_j, \ldots, \lambda_{n+1}$ are $\zeta_\nu$ plus integers and $\Lambda$ collects the two multisets of integers. Since $\Im\zeta_\nu \neq 0$, a head node never meets a tail node, so the multiplicities do not depend on $\nu$ and a single closed form, Eq.~\eqref{eq:simplex_integral_closed_form}, serves all the frequencies. At the fermionic frequencies, the tail exponentials become $e^{(\zeta_\nu + \lambda)\bar\beta} = -e^{\beta\mu} e^{\lambda\bar\beta}$ and the values $I_\Lambda(\bar\beta, \zeta_\nu)$ are those of a rational function of $\zeta$. Replacing $m_D(\vb*r)$ by $m_D(\vb*k)$ (Sec.~\ref{sec:green_function}) gives $G_\sigma(\vb*k, \ii\omega_\nu)$ in the same form.

This method thus provides exact series coefficients in the thermodynamic limit, which can be stored as symbolic functions of $U$, $\beta$ and $\mu$. The series for $\Omega$ can be used to obtain thermodynamic properties such as the density and double occupancy by taking derivatives of Eq.~\eqref{eq:vacuum_coeff_closed_form}. The series for the Green's function can be used to obtain its spectral moments, from which we construct the spectral function $A(\vb*k, \omega)$ on the real axis, as discussed in Sec.~\ref{sec:real_frequency}.
% =====================================================================
\section{From the Matsubara axis to real frequencies}
\label{sec:real_frequency}

\subsection{Pole map}
\label{sec:pole_map}
At each order, the Matsubara values of Eq.~\eqref{eq:green_coeff_closed_form} are those of a rational function of the frequency, which is their unique continuation off the imaginary axis. Let $\Lambda = (\Lambda_0, \Lambda_1)$, with $\Lambda_0$ the head nodes and $\Lambda_1$ the integers $\lambda$ of the tail nodes $\zeta + \lambda$, and $Q_i(z) = \prod_{\lambda \in \Lambda_i} (z - \lambda)$. For $\zeta \notin \mathbb Z$, the contour of Eq.~\eqref{eq:simplex_integral_contour} splits into one circle around each group of nodes, and shifting $z$ by $\zeta$ on the tail circle gives
\begin{equation}
    \begin{aligned}
    I_\Lambda(\bb, \zeta) &= H_\Lambda(\zeta) + e^{\zeta\bb} \, T_\Lambda(\zeta), \\
    H_\Lambda(\zeta) &= \oint_{\mathcal C_0} \frac{\din{z}}{2\pi \ii} \, \frac{e^{\bb z}}{Q_0(z) \, Q_1(z - \zeta)}, \\
    T_\Lambda(\zeta) &= \oint_{\mathcal C_1} \frac{\din{z}}{2\pi \ii} \, \frac{e^{\bb z}}{Q_0(z + \zeta) \, Q_1(z)},
    \end{aligned}
    \label{eq:head_tail_split}
\end{equation}
with $\mathcal C_i$ circles around the integers of $\Lambda_i$. $H_\Lambda$ and $T_\Lambda$ are sums of residues at integers, hence rational in $\zeta$, and the frequency enters the exponentials only through $e^{\zeta\bb}$, which equals $-e^{\beta\mu}$ at the fermionic frequencies. Hence $I_\Lambda(\bb, \zeta_\nu) = F_\Lambda(\zeta_\nu)$, with $F_\Lambda = H_\Lambda - e^{\beta\mu} T_\Lambda$. Its only $\zeta$-dependent factors are the head--tail differences $\lambda - \zeta - \lambda'$, so $F_\Lambda$ has poles at the integers $d = \lambda - \lambda'$, of order at most $n + 1$ (a residue at a node of multiplicity $r$ takes $r - 1$ derivatives of $(\lambda - \zeta - \lambda')^{-r'}$, and $r + r' \leq n + 2$), and it vanishes at infinity, since $\Lambda_0$ and $\Lambda_1$ are non-empty. Thus $F_\Lambda(\zeta) = \sum_{d,p} c_{d,p}(\Lambda) (\zeta - d)^{-p}$, where $c_{d,p}(\Lambda)$ is a finite sum of terms $\bb^k e^{\lambda\bb}$, possibly times $e^{\beta\mu}$, with rational coefficients.

With $U(\zeta_\nu - d) = \ii\omega_\nu - \varepsilon_d$, summing over $\Lambda$ gives $[t^n] G_\sigma(\vb*k, \ii\omega_\nu) = R_n(\ii\omega_\nu)$, with
\begin{equation}
    \begin{gathered}
    R_n(z) = \sum_d \sum_{p=1}^{n+1} \frac{\gamma^{(n)}_{d,p}(\vb*k)}{(z - \varepsilon_d)^p}, \qquad \varepsilon_d = dU - \mu, \\
    \gamma^{(n)}_{d,p}(\vb*k) = (-1)^n U^{p-n-1} \sum_\Lambda P_{n,\Lambda}(\vb*k, \vb*\rho) \, c_{d,p}(\Lambda).
    \end{gathered}
    \label{eq:green_pole_map}
\end{equation}
$R_n$ is analytic in $\mathbb C \setminus \mathbb R$, vanishes at infinity and takes the Matsubara values: it meets the conditions of Baym and Mermin~\cite{baym1961} for the continuation, and these fix it uniquely. Hence $[t^n] G_\sigma(\vb*k, z) = R_n(z)$. Therefore, at every order, the Green's function at real frequencies is a finite sum of poles of order up to $n+1$ at the atomic levels $\varepsilon_d$, with weights exact in $U$, $\beta$ and $\mu$, and no numerical continuation is involved. The real-frequency formulations of the weak-coupling expansion rely on the same property: once the internal integrals or Matsubara sums are done analytically, the continuation $\ii\omega_\nu \to \omega + \ii 0^+$ can be taken symbolically~\cite{taheridehkordi2019,ferrero2020real,vucicevic2020}. At order $0$, $R_0(z) = (\rho_0 + \rho_1)/(z - \varepsilon_0) + (\rho_1 + \rho_2)/(z - \varepsilon_1)$ is the Green's function of the atom.

\subsection{Spectral moments}
\label{sec:spectral_moments}

In this section, $G(z)$ denotes either the momentum-resolved Green's function $G_\sigma(\vb*k,z)$ at a given $\vb*k$ or the local Green's function $G_{\mathrm{loc}}(z) = \int_{\mathrm{BZ}} \frac{\din^2{\vb*k}}{(2\pi)^2} \, G_{\sigma}(\vb*k, z)$, where the integral runs over the Brillouin zone, and $A(\omega) = -\frac{1}{\pi} \operatorname{Im} G(\omega + \ii 0^+)$ is the corresponding spectral function. The pole map gives the coefficients of the moments of the spectral function, which is how real-frequency spectra are obtained in the dynamic high-temperature expansion of spin models~\cite{HTEbjorn2026,HTEbjorn2026_2}. The $j$th moment about $\omega_0$ is
\begin{equation}
    M_j(\omega_0) = \int_{-\infty}^{\infty} \din{\omega} (\omega - \omega_0)^j A(\omega).
    \label{eq:spectral_moments}
\end{equation}
As a formal power series in the hopping, its coefficients are
\begin{equation}
    [t^n] M_j(\omega_0) = \sum_{d,p} \binom{j}{p-1} (\varepsilon_d - \omega_0)^{j-p+1} \gamma^{(n)}_{d,p},
    \label{eq:moments_pole_map}
\end{equation}
with $p \leq n + 1$ and $0^0 = 1$. The proof, given in App.~\ref{app:lehmann}, uses the Lehmann representation, in which every excitation energy of the lattice starts, at $t = 0$, at one of the atomic levels $\varepsilon_d$.

The pole of order $p$ at $\varepsilon_d$ is the $(p-1)$th moment, about $\varepsilon_d$, of the band of excitations that start at $\varepsilon_d$ [Eq.~\eqref{eq:pole_weights_lehmann}], as for the Hubbard bands of Harris and Lange~\cite{harris1967}. Each order $n$ fixes $[t^n] M_j$ for every $j$, and $j = 0$ gives the sum rule $\sum_d \gamma^{(n)}_{d,1} = \delta_{n0}$.

\begin{figure*}[ht!]
    \centering
    \includegraphics[width=\textwidth]{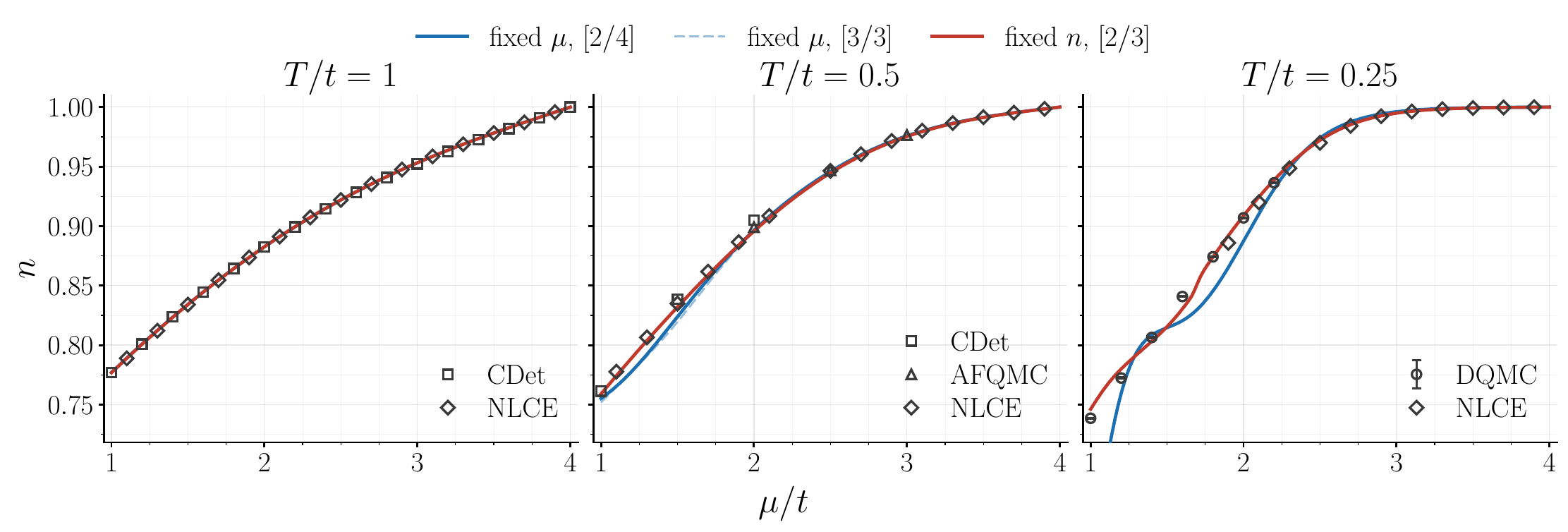}
    \caption{Density vs $\mu/t$ at $U/t=8$ for $T/t=1,0.5,0.25$ on the square lattice in the thermodynamic limit, from the series through $t^{12}$, treated as a series in $y=t^2$. Solid blue curves: $[2/4]$ Pad\'e approximant at fixed $\mu$; dashed blue curves: $[3/3]$ Pad\'e approximant at fixed $\mu$; solid red curves: $[2/3]$ Pad\'e approximant at fixed density; symbols: Wynn resummed NLCE from Ref.~\cite{khatami2011}, CDet, finite-temperature constrained-path AFQMC~\cite{Zhang1999, Xu2025, Feng2026} and DQMC both on an $8 \times 8$ lattice.}
    \label{fig:density_vs_mu}
\end{figure*}

\subsection{Continued fraction}
\label{sec:continued_fraction}
The moments of $A$ can be understood as overlaps of monomials with the spectral measure~\cite{akhiezer1965,simon1998}. Defining the scalar product $\langle f,g\rangle = \int_{-\infty}^{\infty} \din{\omega} f(\omega) g(\omega) A(\omega)$, the moments are $\langle (\omega - \omega_0)^i, (\omega - \omega_0)^j \rangle = M_{i+j}(\omega_0)$. The spectral function is then the spectral measure of the operator $\omegaop$ that multiplies by $\omega$ in the Hilbert space of polynomials and $G$ is the resolvent of this operator~\cite{reed1980,simon1998}. Determining $A$ is thus a diagonalization problem, but the moments only give the matrix elements of $\omegaop$ in the monomial basis, which is not orthonormal. 

Using the Gram--Schmidt procedure, one can construct an orthonormal basis of polynomials~\cite{szego1975,chihara1978,gautschi2004}. These polynomials obey a three-term recurrence relation, such that the matrix representation $\vb J$ of $\omegaop$ in this basis is tridiagonal~\cite{lanczos1950,haydock1972,teschl2000}. The elements $a_k$ and $b_k$ follow from Hankel determinants of the moments, see App.~\ref{app:closures}. They do not depend on $\omega_0$, which only matters for numerical stability. In particular, the first $k$ levels $b_1, \ldots, b_k$ are determined by the moments $M_0, \ldots, M_{2k}$, and $a_0, \ldots, a_{k-1}$ by $M_0, \ldots, M_{2k-1}$.

Since $G(z) = (z-\vb J)^{-1}_{00}$, repeated Schur complements give $G(z)$ as a continued fraction~\cite{stieltjes1894,wall1948,mori1965,viswanath1994recursion}, as in the dynamic high-temperature expansion~\cite{HTEbjorn2026_2}
\begin{equation}
    G(z) = \cfrac{1}{z-a_0 - \cfrac{b_1^2}{z-a_1 - \cfrac{b_2^2}{z-a_2 - \cdots}}}.
    \label{eq:continued_fraction}
\end{equation}
If the series for the Green's function is known up to order $N$, then the first $N/2$ levels of the continued fraction can be determined. The remaining undetermined levels can be approximated by a \emph{terminator} $T(z)$, a function that extrapolates the tail of the continued fraction~\cite{Viswanath1994}. Closing the fraction with $T$ allows the limit $z \to \omega + \ii 0^+$ to be taken exactly, giving an approximation of the spectral function $A(\omega)$. In practice, the choice of $T$ is not unique and how much it affects $G(z)$ can be used as a convergence and error check. We call a \emph{closure} the choice of the fraction (a single one, or one per band as below), of its depth, and of its terminator. 

When the Hubbard bands are separated by a gap, as in the Mott regime where $U$ exceeds the bandwidth $8t$, a single fraction for $A$ is a poor choice. Across a gap its coefficients do not converge but oscillate~\cite{turchi1982}, with $b_k^2$ alternating between values of order $U^2$ and $t^2$. A terminator built from the last levels cannot follow this, and a truncated fraction can put a spurious pole in the gap. We then use one fraction per band, $G = \sum_d G_d$, where $G_d$ is the fraction of Eq.~\eqref{eq:continued_fraction} with numerator $M^{(d)}_0$, built from the moments of band $d$ about $\varepsilon_d$. By Sec.~\ref{sec:spectral_moments}, these are
\begin{equation}
    M^{(d)}_j = \sum_{n \geq j} t^n \gamma^{(n)}_{d,j+1}.
    \label{eq:band_moments}
\end{equation}
A constant terminator, which repeats the last coefficients, closes a fraction with a single continuum and isolated poles. It therefore assumes that the spectrum of the fraction lies on one interval, for which the coefficients tend to constants at large $k$~\cite{viswanath1994recursion}, and it cannot represent a gap. With the split, this assumption is made for each band instead of for the whole spectrum. With the few levels that the series fixes, we cannot check that the coefficients settle, and the spread over the closures (Sec.~\ref{sec:spectral_results}) estimates the effect of the terminator. The split costs no levels: since $p \leq n + 1$, $M^{(d)}_j$ starts at order $t^j$, so a series to order $N$ gives $M^{(d)}_0, \dots, M^{(d)}_N$, and each $G_d$ has the levels $b_k$ with $2k \leq N$, as a single fraction does.

Whether the bands are separated is a property of the spectrum on the real axis, which is not known in advance. Each atomic level is broadened by the hopping into a band of width of order $8t$, so we split the bands for $U > 8t$. For smaller $U$, the bands are expected to overlap on the real axis, and we use a single fraction built from the moments of Eq.~\eqref{eq:moments_pole_map}.

\begin{figure*}[ht!]
    \centering
    \includegraphics[width=\textwidth]{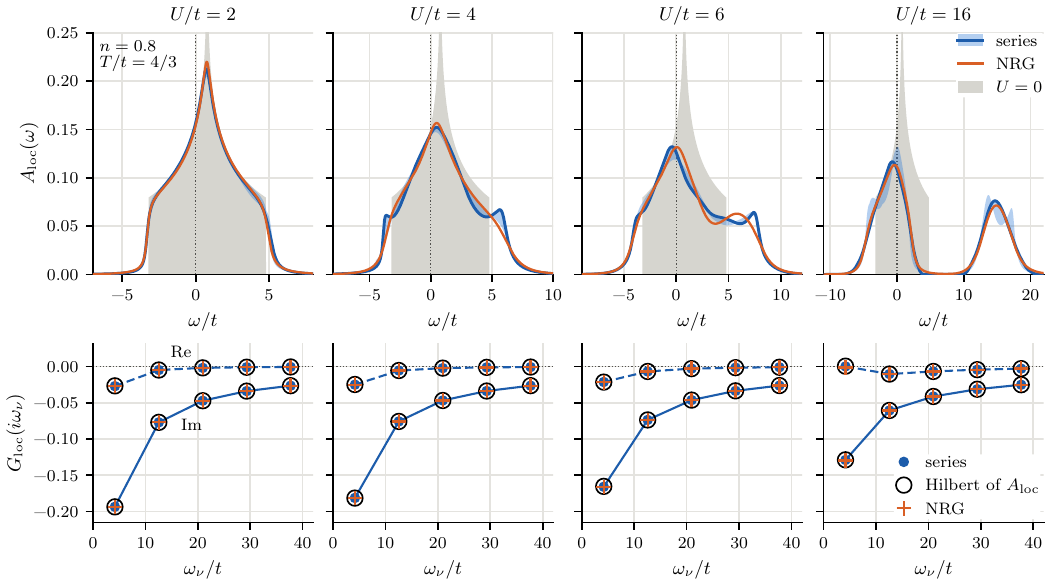}
    \caption{Local spectral function and Matsubara frequency local Green's function at $n=0.8$ and $T/t = 4/3$ for various interaction strengths $U$ on the 2d square lattice Hubbard model. Top row: local spectral function. Blue shaded area: range over the closures; orange curve: NRG data; grey shaded area: non-interacting ($U=0$) local density of states. Bottom row: local Green's function at the first five Matsubara frequencies; solid blue lines: imaginary part; dashed blue lines: real part. Blue circles: series through $t^{10}$; orange curve: NRG data; open circles: Hilbert transform of the reconstructed $A_{\mathrm{loc}}$. }
    \label{fig:spectral}
\end{figure*}

\section{Results}
\label{sec:results}
\subsection{Density as a function of chemical potential}
\label{sec:density}
We obtain the series coefficients for the density $n$ from the grand potential Eq.~\eqref{eq:vacuum_coeff_closed_form} using $n = -\frac{1}{N_{\mathrm s}} \pdv{\Omega}{\mu}$ up to order $t^{12}$. The chemical potential enters the coefficients of $\Omega$ through the atomic weights $\vb*\rho$; the derivative is taken analytically, so that the coefficients of the density are exact functions of $\mu, \beta, U$. We first benchmark the method on a two-site cluster, where the coefficients of $\Omega$ can be computed independently by exact diagonalization. The two agree to a relative accuracy of $10^{-10}$ through order $t^6$, for several values of $U$, $\mu$ and $\beta$. Since the site sums are unrestricted, the diagrams that contribute are the same as on the square lattice, with $m_D = 1$ instead of the square-lattice multiplicity. This tests the sign, the symmetry factor and the time integral of every diagram through this order. On Fig.~\ref{fig:density_vs_mu}, we show the density as a function of the chemical potential, in the thermodynamic limit on the 2d square lattice for $U/t=8$, $T/t=1,0.5$ and $0.25$ and for $\mu/t$ in the range $[1,4]$.

We chose $U/t=8$, where the interaction equals the non-interacting bandwidth $8t$, at the crossover to the Mott regime. This is a standard benchmark for the 2d Hubbard model~\cite{leblanc2015} and it is close to the interactions and temperatures realized in cold-atom experiments. For instance, the equation of state of the 2d Hubbard model has been measured experimentally at $U/t=8.2$ down to $k_{\mathrm{B}} T/t = 0.67$~\cite{cocchi2016} and long-range antiferromagnetic correlations have been observed at $U/t=7.2$ and $T/t=0.25$~\cite{mazurenko2017cold}. The temperature $T/t=0.25$ is also the lowest reached by NLCE at this coupling~\cite{khatami2011}. 

On the square lattice, the free multiplicity of the diagrams contributing to the grand potential with an odd number of lines is $m_D = 0$ (Sec.~\ref{sec:diagrams}), so the series for the density is a series in $y = t^2$, with seven coefficients through $t^{12}$, the zeroth-order term being the atomic density. We resum this series in $y$ and evaluate it at the physical hopping $y=1$. 

A Pad\'e approximant replaces the truncated series by a ratio of polynomials with the same Taylor coefficients. Since it can reproduce the singularities that limit the radius of convergence, it typically converges well beyond it~\cite{baker1996}, and it is the standard way to extrapolate lattice series expansions~\cite{oitmaa2006}. We employ two different Pad\'e resummation schemes. 

The first is a Pad\'e approximant at fixed $\mu$, which gives the density as a function of $\mu$.

The second scheme resums a shift of the chemical potential at fixed density. The idea is to invert the series: instead of computing the density at a given $\mu$, we compute, as a series in $y$, the chemical potential needed to reach a given density, and resum that series. Since the atomic density is known exactly, the hopping only enters through the shift of $\mu$ away from its atomic value. This type of resummation strategy has been used in high-temperature expansions~\cite{putikka1994,putikka1998} and Diagrammatic Monte Carlo~\cite{simkovic2022}. In practice, we apply this inversion not to the density itself but to the contribution of the lower atomic level, which respects particle--hole symmetry (App.~\ref{app:level_split}).

We use the diagonal and near-diagonal $[l/m]$ Pad\'e approximants, $|l-m| \leq 2$, built from all the coefficients through $t^{12}$. We discard any approximant with a pole on the real axis at $0 < y_{\mathrm p} < 3t^2$. Such a pole is spurious, since $n$ and $\delta\mu$ are finite at every real hopping. This excludes the fixed-$\mu$ $[3/3]$ approximant at $T/t = 0.25$, and at $T/t = 1$ for $\mu/t \lesssim 1.4$. At fixed density, it removes a few points, across which we interpolate; at $T/t = 0.25$, this concerns $1.09 \lesssim \mu/t \lesssim 1.65$. The cutoff $3t^2$ is arbitrary, but the solid curves of Fig.~\ref{fig:density_vs_mu} do not change when it is varied between $1.01t^2$ and $5t^2$. Among the remaining approximants, we keep those with the correct growth in $t$ at fixed $T$ and $U$. At fixed $\mu$, the density is bounded, which requires $l \leq m$ and excludes $[4/2]$. At fixed density, $\delta\mu$ grows at most linearly, which requires $l < m$ for the approximants of $\delta\mu/y$ and excludes $[3/2]$. This does not constrain the value at $y = 1$ directly, but it matters when $t/T$ is large: $[3/2]$ changes the density by at most \num{2e-4} at $T/t = 1$, but by up to $0.23$ at $T/t = 0.25$, where it also gives a negative compressibility.

The results are compared to the numerical data of NLCE from Ref.~\cite{khatami2011}, up to order $9$ with Wynn resummation and CDet, both in the thermodynamic limit, and from AFQMC and DQMC on an $8 \times 8$ lattice, see Fig.~\ref{fig:density_vs_mu}.

At $T/t = 1$, both schemes agree with each other and with NLCE to \num{3e-4}, and with CDet to about \num{1e-3}. At $T/t = 0.5$, the fixed-density curve lies within \num{4e-3} of NLCE and AFQMC, and within \num{1e-2} of CDet, which itself differs from AFQMC by \num{6e-3} at $\mu = 2t$. The fixed-$\mu$ approximants differ from NLCE by up to \num{1.6e-2}, although they agree with each other to \num{5e-3}: their spread is not an uncertainty, since they all miss the order $t^{14}$. At $T/t = 0.25$, the fixed-density curve stays within \num{6e-3} of NLCE and about \num{1e-2} of DQMC, whereas the fixed-$\mu$ $[2/4]$ approximant deviates from DQMC by up to $0.13$, at the lowest $\mu$. The statistical errors of DQMC are below \num{6e-4}, but its lattice is finite, so the remaining difference may include finite-size effects.

\subsection{Spectral function}
\label{sec:spectral_results}
We compute the series coefficients of the Green's function $G_\sigma(\vb*k, \ii \omega_\nu)$ to order $t^{10}$ on the 2d square lattice Hubbard model at density $n=0.8$ and temperature $T/t=4/3$ for the interaction strengths $U/t=2,4,6$ and $16$ ($U/t = 10$ is shown in Fig.~\ref{fig:spectral_intro}). From this series, we obtain the coefficients of the spectral moments at every $\vb*k$ and use the continued fraction method of Sec.~\ref{sec:continued_fraction} to extract $A(\vb*k,\omega)$, whose average over the Brillouin zone is the local spectral function $A_{\mathrm{loc}}(\omega)$. The hopping is set to its physical value $t = 1$ in the moments. At every $\vb*k$, we take the partial sums of the series coefficients of the moments $M_j(\vb*k)$, or of the band moments $M^{(d)}_j(\vb*k)$ of Eq.~\eqref{eq:band_moments}, through $t^{10}$, and compute $a_k$ and $b_k$ from the resulting numbers. For each $U$, the chemical potential is the solution of $n(\mu) = 0.8$, where $n(\mu)$ is obtained from the density series through $t^{12}$ with the fixed-density scheme of Sec.~\ref{sec:density}. This single value of $\mu$ is used at every order and every $\vb*k$. At this $\mu$, the Pad\'e approximants at fixed $\mu$ give the same density to within \num{5e-4}. The results are compared to DMFT with an NRG solver in Fig.~\ref{fig:spectral}.

With the series through $t^{10}$, the spectral function is controlled only for $T/t \gtrsim 1$: we judge it by the agreement between the Pad\'e approximants of the Matsubara series and by the spread of the closures, which both remain small only in this range (see below for $T/t = 4/3$). Hence $T/t = 4/3$ is close to the lowest temperature we can reach. This is nonetheless a relevant regime. Numerical analytic continuation~\cite{jarrell1996} is particularly hard: the Matsubara frequencies are spaced by $2\pi T \approx 8.4t$, comparable to the bandwidth $8t$, so that only a few of them constrain the structure of the spectrum, whereas the continued fraction is evaluated directly on the real axis.

At every $\vb*k$, we build the continued fraction of $G_\sigma(\vb*k,z)$ from its own moments, as a single fraction for $U/t \le 6$ and as one fraction per Hubbard band for $U/t = 10, 16$, and close it with a constant terminator or a linear terminator. We keep only the closures that give a non-negative spectral function and that reproduce the sum rule, the density and the Matsubara series within fixed tolerances (App.~\ref{app:closures}). The local spectral function is the average over the Brillouin zone, converged to $1\%$.

We compare our results to DMFT~\cite{georges1996} calculations at the same density and temperature. In order to directly obtain the real-frequency spectral function, the underlying quantum impurity problem is solved by NRG~\cite{bulla2001} using the TRIQS library~\cite{triqs} with the NRG Ljubljana interface~\cite{nrgljubljana, zitko2009}. We obtain the lattice spectral function, $A_{\mathrm{NRG}}(\omega) = -\frac{1}{\pi} \Im \int \din{\varepsilon} \, \rho_0(\varepsilon) \, [\omega + \mu - \varepsilon - \Sigma_{\mathrm{imp}}(\omega)]^{-1}$, with $\rho_0$ the density of states at $U = 0$, as well as its Hilbert transform at the Matsubara frequencies. 

The strong-coupling series gives the self-energy at every $\vb*k$, through the irreducible Green's function $\Gamma_\sigma(\vb*k, \ii\omega_\nu)$. It is the sum of all one-line-irreducible connected diagrams with two external lines, i.e.\ the diagrams of the Green's function that remain connected when any single internal line is cut (the other diagrams are chains of such parts joined by single hopping lines), and it is related to the Green's function by
\begin{equation}
    G_\sigma(\vb*k, \ii \omega_\nu) = \frac{\Gamma_\sigma(\vb*k, \ii \omega_\nu)}{1 - \epsilon_{\vb*k} \Gamma_\sigma(\vb*k, \ii \omega_\nu)},
    \label{eq:irreducible_vertex}
\end{equation}
where $\epsilon_{\vb*k} = -2t(\cos k_x + \cos k_y)$. Hence $\Sigma_\sigma(\vb*k, \ii\omega_\nu) = \ii\omega_\nu + \mu - \Gamma_\sigma^{-1}(\vb*k, \ii\omega_\nu)$, in which $\epsilon_{\vb*k}$ cancels. At $\ii\omega_0$, $\Sigma$ varies over the Brillouin zone by at most $4.1\%$ of its dynamic part $\Sigma - Un/2$, and by $1.6\%$ at $U/t = 16$. Almost all of this variation is in the nearest-neighbor harmonic $\cos k_x + \cos k_y$, the remainder being below $0.3\%$. The zone average of $\Sigma$ differs from $\Sigma_{\mathrm{imp}}$ by $0.9\%$ to $1.7\%$ of the same quantity. At $T/t = 4/3$ the self-energy is thus local to a few percent, which is why DMFT works well here.

The closures differ from each other by up to $3\%$ at $U/t = 2$ and $12\%$ at $U/t = 16$. The weight of $A_{\mathrm{NRG}}$ outside the shaded regions of Figs.~\ref{fig:spectral_intro} and~\ref{fig:spectral} is at most $5\%$, at $U/t = 6$. The main visible difference is the shoulders of the series result near the band edges at $U/t = 4$ and $6$, which are absent in NRG. At $U/t = 4$, they appear at depth 4 but not at depth 3, which is closer to NRG. They are not an artifact of the terminator: the same closures, applied to the moments of the DMFT spectrum, reproduce $A_{\mathrm{NRG}}$ to $2\%$ without shoulders. We attribute them to the deepest levels of the fraction, which are not converged at order $t^{10}$. The moments themselves change by at most $2\%$ between orders $t^8$ and $t^{10}$ after averaging over the Brillouin zone, but the $b_k^2$ are ratios of Hankel determinants of the moments, Eq.~\eqref{eq:jacobi_coefficients}, in which large terms cancel. This cancellation becomes stronger as $k$ increases, so the truncation error grows from level to level. At these values of $U$, the first two levels are converged, whereas the deepest ones still change substantially between the last two orders. Since all closures use the same truncated moments, their spread does not include this error.

As $U$ increases, the Hubbard bands separate. At $U/t = 10$ the weight between them does not vanish: its minimum is $0.002$ to $0.016$ across the closures, and $0.009$ in NRG. At $U/t = 16$ it falls below \num{1e-4} in every closure and to \num{5e-4} in NRG, so a gap opens between the bands. In the per-band fractions its edges are those of the terminators, so the series at this order does not fix its width.

\section{Conclusion and outlook}
\label{sec:conclusion}

To conclude, we have presented a systematic expansion of the partition function around the atomic limit in the presence of sources, based on Metzner's linked-cluster expansion~\cite{metzner1991}. The diagrammatic rules for observables follow from derivatives of $\ln Z[K]$ with respect to the sources, and the imaginary-time integrals of the diagrams for the grand potential and the Green's function are computed exactly by residue calculus. The resulting series coefficients are exact in the thermodynamic limit and symbolic in the interaction, the chemical potential and the temperature. A single computation of the coefficients therefore gives the series at every value of these parameters. With the symbolic form, the derivatives with respect to $\mu$ required by the fixed-density resummation are known in closed form, and each coefficient of the Green's function is a rational function of the frequency, from which the series coefficients of the spectral moments follow, and hence the real-frequency spectra.

We have applied the method to the density as a function of $\mu$ at $U/t = 8$. With the fixed-density resummation, the series agrees with numerical linked-cluster expansions down to $T/t = 0.25$, and is consistent with AFQMC and DQMC on finite lattices, while being itself free of finite-size effects and statistical errors. The strong-coupling expansion thus provides a complementary approach in the regime where the interaction exceeds the bandwidth, which is difficult for expansions in the interaction, and where cluster methods are limited by the size of the clusters. The fixed-density resummation is a post-processing step on the same coefficients, and it could be generalized to other observables without additional diagrammatic calculations.

We have also computed the spectral function at $n = 0.8$ and $T/t = 4/3$, from $U/t = 2$ to $16$. It is obtained directly on the real axis, from a continued fraction built on the spectral moments, whose series coefficients are exact, without ill-conditioned numerical analytic continuation, and it shows the opening of the Mott gap between the Hubbard bands as $U$ increases. With the series through $t^{10}$, the spectral function is controlled only at fairly high temperatures, $T/t \gtrsim 1$. Higher orders would lower this limit, but the cost of the coefficient at order $n$ grows as $O(n!)$ times the number of diagrams, since the coefficients are tabulated for all time orderings. In this regime, the local spectral function is very close to that of DMFT. Unlike DMFT, however, the expansion does not assume a local self-energy: it gives $\Sigma_\sigma(\vb*k, \ii\omega_\nu)$ at every momentum, and shows that it is local to within a few percent, which explains why DMFT is accurate here.

\begin{figure}[h!]
    \centering
    \includegraphics[width=\columnwidth]{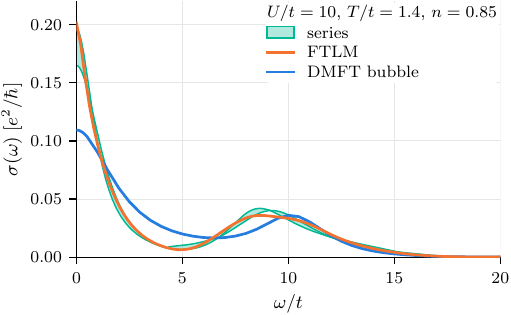}
    \caption{Optical conductivity $\sigma(\omega)$ at $U/t = 10$, $n=0.85$ and $T/t = 1.4$ on the 2d square lattice. Shaded green: continued fraction result in the thermodynamic limit from the series through $t^{10}$, with one fraction of depth 2 per band; the shaded area is the range between a constant and a linear terminator. Orange: finite-temperature Lanczos method (FTLM) on a ${4 \times 4}$ cluster; blue: DMFT without vertex corrections (bubble), both from Ref.~\cite{vranic2020charge}.}
    \label{fig:conductivity}
\end{figure}

While DMFT is a good approximation for the spectral function in this regime, it may be less reliable for transport. In DMFT, the vertex corrections to the conductivity vanish~\cite{georges1996}, and the conductivity reduces to the bubble. A natural next step is therefore to extend the method to two-particle correlation functions, which are second derivatives of $\ln Z[K]$ with respect to the sources. The optical conductivity follows from the current-current correlation function
\begin{equation}
    \Pi_{xx}(\ii \Omega_\nu) = \int_0^\beta \din{\tau} e^{\ii \Omega_\nu \tau} \expval*{\jop_x(\tau) \jop_x(0)}_{\mathrm{c}},
    \label{eq:current_current_correlation}
\end{equation}
where $\Omega_\nu$ is a bosonic Matsubara frequency, $\jop_x$ is the horizontal component of the current operator and $\expval*{\Aop \Bop}_{\mathrm{c}} = \expval*{\Aop \Bop} - \expval*{\Aop} \expval*{\Bop}$. As a series in the hopping, $\Pi_{xx}$ is the sum of connected diagrams with two marked horizontal parallel lines, and its continued fraction gives $\sigma(\omega)$ directly on the real axis. Figure~\ref{fig:conductivity} shows a first result at $U/t = 10$, $n = 0.85$ and $T/t = 1.4$, where FTLM data are available~\cite{vranic2020charge}. The series agrees with FTLM within the spread of the terminators, both for the Drude peak and for the peak from transitions between the Hubbard bands, whereas the DMFT bubble underestimates the dc conductivity by 30 to 45\%. For transport, the temperatures reached by the method, $T \gtrsim t$, are those of the bad metal. In cold-atom experiments at $U/t \approx 7.4$ and $n = 0.82$, the resistivity is linear in $T$ and exceeds the Mott--Ioffe--Regel limit~\cite{werman2016} above $T/t \approx 1.3$, and DMFT overestimates it at high temperature~\cite{brown2019bad}. For spin models, the dynamic high-temperature expansion has already been used to compute spin diffusion and compare it with cold-atom experiments~\cite{HTEfitzner2026}. Future work can therefore focus on transport in this regime, in the thermodynamic limit and without analytic continuation, and explore systematically the role of vertex corrections in bad-metallic transport.

\section{Acknowledgements}
We thank Björn Sbierski and Erik Fitzner for a critical reading of the manuscript and for stimulating discussions, especially regarding the continued fraction method.
We thank Chunhan Feng, Yu-Feng Song and Shiwei Zhang for providing AFQMC and DQMC data, and Gerard Pascual L\'opez for sharing the CDet data for the density of the 2d square lattice Hubbard model.
This work was granted access to the HPC resources of TGCC and IDRIS under the allocation A0210510609 attributed by GENCI (Grand Equipement National de Calcul Intensif). The Flatiron Institute is a division of the Simons Foundation.

% =====================================================================
\appendix

\section{Grassmann Fa\`a di Bruno}
\label{app:faa_di_bruno}
Equation~\eqref{eq:moment_cumulant_expansion} is the zero-source form of a Fa\`a di Bruno formula for Grassmann derivatives. Let $\xi_1, \dots, \xi_n$ generate a Grassmann algebra. An element $F$ is even (odd), with parity $|F| = 0$ ($1$), if it is a sum of products of an even (odd) number of generators. Even elements commute with everything, and left derivatives $\partial_a = \pdv{\xi_a}$, like functional derivatives, obey the graded Leibniz rule
\begin{equation}
    \partial_a (FG) = (\partial_a F) G + (-1)^{|F|} F \partial_a G.
    \label{eq:graded_liebniz}
\end{equation}
For an even $g = g_0 + s$, with $g_0$ a number, and a smooth $f$, $f(g) = \sum_r f^{(r)}(g_0)\, s^r / r!$ is finite since $s^r = 0$ for $2r > n$ (formal for the sources). As $s$ is even, $\partial_a s^r = r s^{r-1} \partial_a g$, so that $\partial_a f(g) = f'(g)\, \partial_a g$, and the $f^{(k)}(g)$ are even.

We take $m \leq n$ distinct derivatives ($\partial_a^2 = 0$), numbered so that the string is $\partial_m \cdots \partial_1$. For a partition $\mathcal P$ of $\{1, \dots, m\}$ into blocks $B_1, \dots, B_k$, $\partial_B$ is the product of the $\partial_a$, $a \in B$, in decreasing order of $a$, and the sign $\epsilon_{B_1 \cdots B_k}$ is defined by
\begin{equation}
    \partial_m \cdots \partial_1 = \epsilon_{B_1 \cdots B_k}\, \partial_{B_1} \cdots \partial_{B_k}
    \label{eq:grassmann_partition_sign}
\end{equation}
(e.g.\ $\epsilon = -1$ for $\{\{1,3\},\{2,4\}\}$, whose blocks interleave). Then
\begin{equation}
    \partial_m \cdots \partial_1 f(g) = \sum_{\mathcal P \in \Pi_m} \epsilon_{B_1 \cdots B_k}\, f^{(k)}(g)\, (\partial_{B_1} g) \cdots (\partial_{B_k} g),
    \label{eq:faa_di_bruno_grassmann}
\end{equation}
where $\Pi_m$ is the set of all partitions of $\{1, \dots, m\}$ and $k = |\mathcal P|$. Since $\partial_B g$ has the parity of the string $\partial_B$, another order of the blocks, or of the symbols in a block, changes the sign and the product alike.

The proof is by induction on $m$, from $f(g) = f(g)$ at $m = 0$. Assume that Eq.~\eqref{eq:faa_di_bruno_grassmann} holds for some $m < n$, and apply $\partial_{m+1}$ from the left. With $F_j = \partial_{B_j} g$ for the blocks of each $\mathcal P$, the graded Leibniz rule~\eqref{eq:graded_liebniz} and the chain rule give
\begin{equation}
    \begin{split}
        &\partial_{m+1} \cdots \partial_1 f(g) \\
        &\quad = \sum_{\mathcal P \in \Pi_m} \epsilon_{B_1 \cdots B_k} \Bigl[ f^{(k+1)}(g)\, (\partial_{m+1} g)\, F_1 \cdots F_k \\
        &\qquad + \sum_{j=1}^{k} (-1)^{\sum_{i<j} |B_i|} f^{(k)}(g)\, F_1 \cdots (\partial_{m+1} F_j) \cdots F_k \Bigr],
    \end{split}
    \label{eq:faa_di_bruno_step}
\end{equation}
since $f^{(k)}(g)$ is even and $F_i$ has the parity of $|B_i|$. In the bracket, the first term is the term of the partition $(\{m+1\}, B_1, \dots, B_k)$ of $\{1, \dots, m+1\}$, and the $j$-th term that of $(B_1, \dots, B_j \cup \{m+1\}, \dots, B_k)$: as $m + 1$ comes first in decreasing order, $\partial_{m+1} F_j = \partial_{B_j \cup \{m+1\}} g$. The symbol $\partial_{m+1}$ picks up the same signs on its way to the front of $\partial_{B_j}$ in $\partial_{m+1} \partial_m \cdots \partial_1 = \epsilon_{B_1 \cdots B_k}\, \partial_{m+1} \partial_{B_1} \cdots \partial_{B_k}$, none for the first term and $(-1)^{\sum_{i<j} |B_i|}$ for the $j$-th, so that every term carries the sign~\eqref{eq:grassmann_partition_sign} of its partition. Each partition of $\{1, \dots, m+1\}$ arises once, from the one left by removing $m + 1$, so that Eq.~\eqref{eq:faa_di_bruno_step} is Eq.~\eqref{eq:faa_di_bruno_grassmann} for $m + 1$.

At zero sources, odd elements vanish: only even blocks survive, with $f^{(k)}(g_0)$ and commuting factors, and exchanging two even strings costs no sign, so that $\epsilon_{B_1 \cdots B_k} \equiv \epsilon(\mathcal P)$ no longer depends on the order of the blocks. For $f = \exp$, $g = \ln M$ and, after renaming, the string $\partial_{1'} \partial_1 \cdots \partial_{n'} \partial_n$ that defines $G^0_n$, with $\partial_i = \delta / \delta \bar\xi(x_i)$ and $\partial_{i'} = \delta / \delta \xi(x_{i'})$, we have $f^{(k)}(g_0) = M[0,0] = 1$, and only balanced blocks survive, as the atomic Hamiltonian conserves the particle number. Listing such a block as $(i_1, \dots, i_{m_B} \mid j_1', \dots, j_{m_B}')$ and ordering $\partial_B = \partial_{j_1'} \partial_{i_1} \cdots \partial_{j_{m_B}'} \partial_{i_{m_B}}$ as in $C^0_{m_B}$ gives $\partial_B \ln M|_0 = C^0(x(B) \mid x'(B))$. Let the pairing $\pi \in \mathcal S_n$ send $i_k$ to $j_k$ in every block. The pairs $\partial_{j'} \partial_i$ are even and commute, so that $\prod_B \partial_B = \partial_{\pi(1)'} \partial_1 \cdots \partial_{\pi(n)'} \partial_n$ is the string with its primed symbols permuted by $\pi$, and $\epsilon(\mathcal P) = \sgn \pi$: Eq.~\eqref{eq:faa_di_bruno_grassmann} at zero sources is Eq.~\eqref{eq:moment_cumulant_expansion}.

\emph{Relabelling.} We now prove Eq.~\eqref{eq:relabelling} and $w(s \cdot \mathcal P) = w(\mathcal P)$.
Write $\partial_i = \delta/\delta\bar\xi(x_i)$ and $\partial_{i'} = \delta/\delta\xi(x_{i'})$. The term of $\mathcal P$ in Eq.~\eqref{eq:moment_cumulant_expansion} is obtained by reordering the anticommuting derivatives of $G^0_n$ block by block,
\begin{equation}
    \partial_{1'} \partial_1 \cdots \partial_{n'} \partial_n = \epsilon(\mathcal P) \prod_{B \in \mathcal P} \partial_B,
    \label{eq:string_identity}
\end{equation}
where $\partial_B$ is a string of the derivatives of block $B$, and $\partial_B \operatorname{ln} M$ at zero sources is the cumulant $C^0(x(B) \mid x'(B))$, with its arguments in the order of the string. Writing $\partial_B$ in another order changes $\epsilon(\mathcal P)$ and the cumulant by the same sign, so that their product is fixed by $\mathcal P$ alone (see above).

Now rename every label $a$ as $s(a)$ in Eq.~\eqref{eq:string_identity}. The left-hand side is unchanged, because the pairs $\partial_{i'} \partial_i$ commute with each other. On the right-hand side, each $\partial_B$ becomes a string of the derivatives of $s(B)$, with the same sign $\epsilon(\mathcal P)$ in front. The renamed identity is therefore Eq.~\eqref{eq:string_identity} for $s \cdot \mathcal P$, and each of its cumulants is that of $\mathcal P$ with $x_a$ replaced by $x_{s(a)} = (s^{-1} \cdot x)_a$:
\begin{equation}
    \begin{gathered}
    \epsilon(s \cdot \mathcal P) \prod_{B \in s \cdot \mathcal P} C^0(x(B) \mid x'(B)) = \\
    \epsilon(\mathcal P) \prod_{B \in \mathcal P} C^0\bigl((s^{-1} \cdot x)(B) \mid (s^{-1} \cdot x')(B)\bigr).
    \end{gathered}
    \label{eq:relabelled_cumulants}
\end{equation}
Finally, the substitution $(x,x') \to (s \cdot x, s \cdot x')$ only permutes the factors of $\int \din{x} \din{x'}$, so that $w(s \cdot \mathcal P) = w(\mathcal P)$.

\section{Atomic cumulants on a simplex}
\label{app:cumulant_simplex}
We derive Eq.~\eqref{eq:vertex_simplex} for a vertex with $m$ incoming and $m$ outgoing lines, on an ordering of its $2m$ distinct times. For one atom, the derivative of $M$ that defines $G^0_m$ is the atomic Green's function $G^{\mathrm{at}}_m(x \mid x') = \expval{\Top_\tau \cdag(x_{1'}) \cop(x_1) \cdots \cdag(x_{m'}) \cop(x_m)}_{\mathrm{at}}$, with $x = (\tau, \sigma)$. Let $\Oop_k$ be the operator with the $k$-th largest time $t_k$. Time ordering gives $\Oop_1(t_1) \cdots \Oop_{2m}(t_{2m})$, times the sign of the reordering, and inserting atomic eigenstates between the operators gives the spectral representation on this ordering~\cite{halbinger2023spectral},
\begin{equation}
    G^{\mathrm{at}}_m(x \mid x') = \sum_\alpha \rho_\alpha s_\alpha \exp\Bigl[ \sum_{k=1}^{2m} t_k (E_{\alpha_k} - E_{\alpha_{k+1}}) \Bigr],
    \label{eq:green_lehmann_simplex}
\end{equation}
where $\rho_\alpha = e^{-\beta E_\alpha} / Z_{\mathrm{at}}$, the chain $\ket{\alpha_k} \propto \Oop_k \ket{\alpha_{k+1}}$ starts from $\ket{\alpha_{2m+1}} = \ket{\alpha}$, and $s_\alpha \in \{0, \pm 1\}$ is $\mel{\alpha}{\Oop_1 \cdots \Oop_{2m}}{\alpha}$ times the sign of the reordering. A fermion operator sends an atomic eigenstate to zero or to one other eigenstate, with amplitude $\pm 1$, so that the start state fixes the chain, and $\Oop_{2m}$ annihilates two of the four atomic states: the sum has at most two terms. Their start states differ by one particle, so we label them by their particle number $N$, with $\rho_\alpha = \rho_N$ of Eq.~\eqref{eq:seeds}. With $E_\alpha = U d_\alpha - \mu N_\alpha$, the operator of label $a$ contributes $(\eta_a \mu + U \kappa_a) \tau_a$ to the exponent, with $\kappa_a \in \{0, -\eta_a\}$ its change of double occupancy, and
\begin{equation}
    G^{\mathrm{at}}_m(x \mid x') = e^{\mu \sum_a \eta_a \tau_a} \sum_{N} s_N \rho_N\, e^{U \sum_a \kappa_{N,a} \tau_a}.
    \label{eq:green_simplex}
\end{equation}

Equation~\eqref{eq:faa_di_bruno_grassmann} with $f = \ln$ and $g = M$, for which $f^{(k)}(g_0) = f^{(k)}(1) = (-1)^{k-1} (k-1)!$, and the steps that led to Eq.~\eqref{eq:moment_cumulant_expansion} invert it:
\begin{equation}
    \begin{split}
        C^{\mathrm{at}}_m(x \mid x') = \sum_{\mathcal P \in \Pi_m} &\epsilon(\mathcal P)\, (-1)^{|\mathcal P| - 1} (|\mathcal P| - 1)! \\
        &\times \prod_{B \in \mathcal P} G^{\mathrm{at}}(x(B) \mid x'(B)).
    \end{split}
    \label{eq:cumulant_from_green}
\end{equation}
The ordering of the $2m$ times orders those of every block, so that each $G^{\mathrm{at}}(x(B) \mid x'(B))$ is given by Eq.~\eqref{eq:green_simplex}, and the prefactors $e^{\mu \eta_a \tau_a}$ multiply to that of the vertex. Expanding the product chooses a start state for every block, and the occupancy vectors of the blocks make up an occupancy vector $\vb*\kappa$ of the vertex. Conversely, $\vb*\kappa$ fixes the start state of every block: the particle numbers of its two chains differ by one at every step, so that one chain is never doubly occupied and has a zero occupancy vector, while the other alternates between one and two particles and has no zero entry. Let $\Pi_m(\vb*\kappa)$ be the partitions for which the restriction of $\vb*\kappa$ to every block $B$ is the occupancy vector of a start state of $G^{\mathrm{at}}(x(B) \mid x'(B))$, with particle number $N_B$ and sign $s_B \neq 0$. Every block holds at least one unprimed label, so that $|\mathcal P| \leq m$, and multiplying by $(\rho_0 + 2\rho_1 + \rho_2)^{m - |\mathcal P|} = 1$ gives Eq.~\eqref{eq:vertex_simplex}, with
\begin{equation}
    \begin{split}
        A^s_v(\vb*\kappa, \vb*\rho) = \sum_{\mathcal P \in \Pi_m(\vb*\kappa)} &\epsilon(\mathcal P)\, (-1)^{|\mathcal P| - 1} (|\mathcal P| - 1)! \\
        &\times (\rho_0 + 2\rho_1 + \rho_2)^{m - |\mathcal P|} \prod_{B \in \mathcal P} s_B \rho_{N_B}.
    \end{split}
    \label{eq:cumulant_simplex_coefficients}
\end{equation}
It is a homogeneous polynomial of degree $m$ in the atomic weights, with integer coefficients, which depends on the ordering and the spins through the signs and the compatible partitions.

\section{Contour representation of the simplex integral}
\label{app:simplex_contour}
In the variables $y_k$ of Sec.~\ref{sec:simplex_integral}, $I_n(\beta, \vb*a)$ is an integral over $n + 1$ positive variables $y_k$ with $\sum_k y_k = \beta$. A Laplace transform in $\beta$ removes this constraint: integrating over $\beta$ and over $y_1, \ldots, y_n$ is the same as integrating over the $n + 1$ independent variables $y_0, \ldots, y_n > 0$, with $\beta = \sum_k y_k$. For $\Re z > \max_k \Re\lambda_k$, Eq.~\eqref{eq:nodes} then gives
\begin{equation}
    \begin{split}
    \int_0^\infty \din{\beta} e^{-z\beta} I_n(\beta, \vb*a) &= \prod_{k=0}^n \int_0^\infty \din{y_k} e^{-(z - \lambda_k) y_k} \\
    &= \prod_{k=0}^n \frac{1}{z - \lambda_k}.
    \end{split}
\end{equation}
Since $I_n$ is smooth in $\beta$ and grows at most exponentially, the Bromwich integral along $\Re z = c$, with $c > \max_k \Re\lambda_k$, inverts this transform at every $\beta > 0$:
\begin{equation}
    I_n(\beta, \vb*a) = \int_{c - \ii\infty}^{c + \ii\infty} \frac{\din{z}}{2\pi \ii} \, \frac{e^{\beta z}}{\prod_{k=0}^n (z - \lambda_k)}.
\end{equation}
The rational factor decays as $|z|^{-(n+1)}$, so by Jordan's lemma an arc at infinity in the half-plane $\Re z < c$ adds nothing. Closing the line with it gives a contour that runs counterclockwise around all the nodes, which is Eq.~\eqref{eq:simplex_integral_contour}.

\emph{Residues.} At a node $\lambda$ of multiplicity $r_\lambda$, the residue of the integrand of Eq.~\eqref{eq:simplex_integral_contour} is the coefficient of $(z-\lambda)^{r_\lambda - 1}$ in $e^{\beta z} g_\lambda(z)$. With $e^{\beta z} = e^{\lambda\beta} \sum_k \beta^k (z-\lambda)^k / k!$, this gives Eq.~\eqref{eq:simplex_integral_answer}. The coefficients $h_{\lambda,j}$ follow from the logarithmic derivative $g_\lambda'/g_\lambda = \sum_{\lambda' \neq \lambda} r_{\lambda'}/(\lambda' - z) = \sum_{m \geq 0} c_m (z - \lambda)^m$, with $c_m = \sum_{\lambda' \neq \lambda} r_{\lambda'} (\lambda' - \lambda)^{-(m+1)}$. Matching the powers of $z - \lambda$ in $g_\lambda' = g_\lambda \, (g_\lambda'/g_\lambda)$ gives
\begin{equation}
    h_{\lambda,0} = \prod_{\lambda' \neq \lambda} (\lambda - \lambda')^{-r_{\lambda'}}, \qquad (j+1)\, h_{\lambda,j+1} = \sum_{m=0}^{j} c_m \, h_{\lambda,j-m}.
    \label{eq:h_recursion}
\end{equation}
For integer nodes, all the $h_{\lambda,j}$ are rational.

\section{Spectral moments from the Lehmann representation}
\label{app:lehmann}
We prove Eq.~\eqref{eq:moments_pole_map}. The proof uses the Lehmann representation on a finite periodic lattice, large enough for the coefficients of order $n$ to be those of the infinite lattice. There, $A(\omega) = \sum_{a,b} w_{ab} \, \delta(\omega - \omega_{ab})$, where the weights $w_{ab}$ and the excitation energies $\omega_{ab} = E_b - E_a$ can be chosen analytic in $t$. Each $\omega_{ab}$ starts at an atomic level, $\omega_{ab} = \varepsilon_{d_{ab}} + \Delta_{ab}$, with $d_{ab}$ the change in the number of doubly occupied sites and $\Delta_{ab}$ a series in $t$. Expanding $1/(z - \varepsilon_d - \Delta_{ab})$ in powers of $\Delta_{ab}$ shows that $[t^n] G(z)$ is a sum of poles at the levels $\varepsilon_d$, of order at most $n + 1$. It agrees with $R_n$ at the Matsubara frequencies, so the two rational functions are equal, and their partial fractions give
\begin{equation}
    \gamma^{(n)}_{d,p} = [t^n] \sum_{d_{ab} = d} w_{ab} \Delta_{ab}^{p-1}.
    \label{eq:pole_weights_lehmann}
\end{equation}
Inserting $\omega_{ab} - \omega_0 = \varepsilon_{d_{ab}} - \omega_0 + \Delta_{ab}$ into $M_j(\omega_0) = \sum_{a,b} w_{ab} (\omega_{ab} - \omega_0)^j$ and expanding binomially gives Eq.~\eqref{eq:moments_pole_map}. Its right-hand side does not depend on the size of the lattice, so the thermodynamic limit is taken order by order.

\section{Fixed-density resummation}
\label{app:level_split}
The fixed-density resummation consists in fixing a target density $n^\ast$ and looking for the shift $\delta\mu$ of the chemical potential at which the density of the lattice, including the corrections due to the hopping, keeps this value, i.e., we solve $n(\mu_0 + \delta\mu) = n^\ast$, where $n_{\mathrm{at}}(\mu_0)= n^\ast$. The coefficients of $\delta\mu$ are then found by requiring that corrections to $n(\mu_0+\delta\mu)$ due to the hopping of orders $t^k$, $k \geq 1$ vanish. In practice, however, $\delta\mu$ itself is a poor quantity to resum: near half filling, the resummation of $\delta\mu$ can overshoot, giving $\mu_0 + \delta\mu > U/2$ for $n^\ast < 1$, which violates particle--hole symmetry. Instead, we use an exact property of the series: at every order in $t$, the density $n(\mu, y)$, a series in $y = t^2$, splits exactly as
\begin{equation}
    \begin{gathered}
    n(\mu, y) = 1 + \varphi(\mu, y) - \varphi(U - \mu, y), \\
    \varphi(\mu, y) = f_{\mathrm{h}}(\mu) + \sum_{k \geq 1} y^k \varphi_k(\mu), 
    \end{gathered}
    \label{eq:level_split_density}
\end{equation}
where $f_{\mathrm{h}}(\mu) = 1/(e^{-\beta(\mu - \mu_{\mathrm h})} + 1)$ is the Fermi function of a level at $\mu_{\mathrm h}$, with $e^{-\beta\mu_{\mathrm h}} = 1 + \sqrt{1 - e^{-\beta U}}$, and each $\varphi_k$ is a polynomial in $f_{\mathrm{h}}$ (see below). At $t = 0$, this is the density of the atom: $f_{\mathrm{h}}(\mu)$ is the occupation of its lower level, at $\mu_{\mathrm h}$, and $f_{\mathrm{h}}(U - \mu)$ the probability that its upper level, at $U - \mu_{\mathrm h}$, is empty. Below, we write $f \equiv f_{\mathrm h}$.

We therefore apply the inversion to $\varphi$ rather than to $n$: its atomic part $f_{\mathrm h}$ is a single Fermi function, so that each value of $\varphi$ corresponds to a single atomic chemical potential. For a reference chemical potential $\mu_0$, we look for the shift $\delta\mu$ at which $\varphi$ keeps its atomic value,
\begin{equation}
    \varphi(\mu_0 + \delta\mu, y) = f(\mu_0), \qquad \delta\mu = \sum_{N \geq 1} \delta\mu_N \, y^N.
    \label{eq:shift_condition}
\end{equation}
Expanding in powers of $\delta\mu$ and collecting the terms of order $y^N$ gives the coefficients one after the other,
\begin{equation}
    \delta\mu_N = -\frac{1}{f'(\mu_0)} \, [y^N] \, \varphi\Bigl( \mu_0 + \sum_{k < N} \delta\mu_k \, y^k, \, y \Bigr),
    \label{eq:shift_coefficients}
\end{equation}
where the derivatives of the $\varphi_k$ at $\mu_0$ are known in closed form, since $f' = \beta f(1 - f)$. We resum $\delta\mu/y$ with its $[2/3]$ Pad\'e approximant in $y$, which uses the six coefficients through $t^{12}$, and evaluate it at $y = 1$. Each $\mu_0$ then gives one point of the curve $\varphi(\mu)$ at the physical hopping, with abscissa $\mu_0 + \delta\mu$ and value $f(\mu_0)$. We interpolate $\operatorname{ln}(1 - \varphi)$ between these points and obtain the density from Eq.~\eqref{eq:density_coefficient_split}.
In short, for each $\mu_0$, Eq.~\eqref{eq:shift_coefficients} gives the series for $\delta\mu$, its Pad\'e approximant at $y = 1$ gives the point $(\mu_0 + \delta\mu, f(\mu_0))$ of $\varphi$ at the physical hopping, and Eq.~\eqref{eq:level_split_density} then gives the density. For $\mu$ well below $U/2$, $\varphi(U - \mu, y)$ is close to one, so that $n = \varphi(\mu, y)$ and $\delta\mu$ is the shift of the chemical potential at fixed density; we keep this name for the scheme.

We prove Eq.~\eqref{eq:level_split_density} and give the form of the $\varphi_k$.

\emph{Two levels.} The atomic partition function factorizes,
\begin{equation}
    \begin{split}
    Z_{\mathrm{at}} &= 1 + 2 e^{\beta\mu} + e^{\beta(2\mu - U)} \\
    &= \bigl[ 1 + e^{\beta(\mu - \mu_{\mathrm h})} \bigr] \bigl[ 1 + e^{\beta(\mu - U + \mu_{\mathrm h})} \bigr],
    \end{split}
    \label{eq:Zat_factorized}
\end{equation}
with $e^{-\beta\mu_{\mathrm h}} = 1 + \sqrt{1 - e^{-\beta U}}$: it is the partition function of two independent levels, at $\mu_{\mathrm h}$ and $U - \mu_{\mathrm h}$. Let $f \equiv f(\mu)$ and $\bar f \equiv f(U - \mu)$, with $f(\mu) = 1/(e^{-\beta(\mu - \mu_{\mathrm h})} + 1)$. The atomic weights of Eq.~\eqref{eq:seeds} are
\begin{equation}
    \rho_0 = (1 - f) \bar f, \quad \rho_2 = f (1 - \bar f), \quad 2\rho_1 = f \bar f + (1 - f)(1 - \bar f),
    \label{eq:seeds_levels}
\end{equation}
and the density of the atom is $2\rho_1 + 2\rho_2 = 1 + f - \bar f$.

\emph{Separation.} On the square lattice, $\Omega$ is a series in $y = t^2$ (Sec.~\ref{sec:density}). Let $\Omega_k = [y^k] \, \Omega / N_{\mathrm s}$, $k \geq 1$. In Eq.~\eqref{eq:vacuum_coeff_closed_form}, $\mu$ enters only through the polynomials $P_{2k,\Lambda}$, which are homogeneous of degree $2k$ in the atomic weights. By Eq.~\eqref{eq:seeds_levels}, $\beta\Omega_k$ is therefore a polynomial in $f$ and $\bar f$, of degree at most $2k$ in each. Since $f$ and $\bar f$ are functions of the same $\mu$, they obey
\begin{equation}
    f \bar f = \frac{f + \bar f - 1}{1 - \theta}, \qquad \theta = e^{-\beta(U - 2\mu_{\mathrm h})} < 1.
    \label{eq:mixed_product}
\end{equation}
Used repeatedly, this identity removes every product of a power of $f$ and a power of $\bar f$, without raising the degree in either: $-\beta\Omega_k = B_k(f) + \tilde B_k(\bar f)$, with $B_k$ and $\tilde B_k$ polynomials of degree at most $2k$. On a bipartite lattice, the particle--hole transformation gives $\Omega_k(U - \mu) = \Omega_k(\mu)$, and $\mu \to U - \mu$ exchanges $f$ and $\bar f$. Averaging the two expressions of $\Omega_k$ replaces $B_k$ and $\tilde B_k$ by their half sum, so that we can take $\tilde B_k = B_k$.

\emph{Density.} With $\partial_\mu f = \beta f(1 - f)$ and $\partial_\mu \bar f = -\beta \bar f (1 - \bar f)$, the coefficient $n_k = -\partial_\mu \Omega_k$ of the density is
\begin{equation}
    n_k(\mu) = \varphi_k(\mu) - \varphi_k(U - \mu), \qquad \varphi_k(\mu) = p_k\bigl( f(\mu) \bigr),
    \label{eq:density_coefficient_split}
\end{equation}
where $p_k(x) = x(1 - x) B_k'(x)$ is a polynomial of degree at most $2k + 1$ that vanishes at $x = 0$ and $x = 1$. Summing over $k$ gives Eq.~\eqref{eq:level_split_density}. The derivatives needed in Eq.~\eqref{eq:shift_coefficients} follow from $\partial_\mu \, p(f) = \beta f(1 - f) \, p'(f)$: they are polynomials in $f(\mu_0)$.

\emph{Coefficients.} Each $p_k$ has $2k$ coefficients, and they are unique: by Eq.~\eqref{eq:mixed_product}, $\bar f = (1 - f)/[1 - (1 - \theta) f]$ is not a polynomial in $f$, so that $p(f) = p(\bar f)$ for all $\mu$ only if $p$ is constant. We obtain them from the values of $n_k$, which are known exactly, at $2k$ values of $\mu$, by solving the linear system of Eq.~\eqref{eq:density_coefficient_split}. Since $p_k$ is a polynomial of known degree, this is an identity and not a fit: at other values of $\mu$, it reproduces $n_k$ to the working precision.

\section{Continued fractions}
\label{app:closures}
\emph{Jacobi coefficients.} The diagonal elements $a_k$ and off-diagonal elements $b_k$ are given by
\begin{equation}
    a_k = \omega_0 + \frac{\tilde D_{k+1}}{D_{k+1}} - \frac{\tilde D_k}{D_k}, \qquad b_k^2 = \frac{D_{k+1} D_{k-1}}{D_k^2},
    \label{eq:jacobi_coefficients}
\end{equation}
where $D_k$ is the Hankel determinant of the moments $M_{i+j}(\omega_0)$ for $i,j = 0, \ldots, k-1$, and $\tilde D_k$ is the same determinant with its last column, $M_{i+k-1}(\omega_0)$, replaced by $M_{i+k}(\omega_0)$, with $D_0 = 1$ and $\tilde D_0 = 0$~\cite{chihara1978}. The coefficients $a_k$ and $b_k$ do not depend on $\omega_0$, which only sets the point about which the moments are taken and controls the numerical conditioning of Eq.~\eqref{eq:jacobi_coefficients}. For the per-band fractions of Sec.~\ref{sec:real_frequency}, we take $\omega_0 = \varepsilon_d$; for a single fraction, we take $\omega_0 = M_1(0)$, the mean of $A(\vb*k, \omega)$ at each $\vb*k$.

\emph{Closures.} At every $\vb*k$ of an $L\times L$ grid, we build the continued fraction of $G_\sigma(\vb*k,z)$ from its own moments and close it with a constant or a linear terminator. At depth $\ell$ we keep $a_0,\dots,a_{\ell-1}$ and $b_1,\dots,b_\ell$, which uses $M_0,\dots,M_{2\ell}$. The constant terminator continues them with $a_k=a_{\ell-1}$ and $b_k=b_\ell$. The linear terminator continues $b_k^2$ along the line through its last two values, $b_k^2 = b_\ell^2 + (k-\ell)(b_\ell^2 - b_{\ell-1}^2)$ for $k > \ell$, with $a_k = (a_{\ell-2}+a_{\ell-1})/2$ for $k \geq \ell$; it requires $\ell \geq 2$, and its sum is a ratio of parabolic cylinder functions. The solid curves in Figs.~\ref{fig:spectral_intro} and~\ref{fig:spectral} use the constant terminator, and the shaded areas include both. For $U/t\le6$ we use one fraction for the whole spectrum. For $U/t=10,16$ we use one fraction per Hubbard band, and close the satellites at $\varepsilon_{-2},\varepsilon_{-1},\varepsilon_2,\varepsilon_3$, each of weight $<5\times10^{-4}$, at depth 1 with a constant terminator. The type, depth and terminator are the same at every $\vb*k$. A closure is kept only if $b_1^2,\dots,b_\ell^2>0$ at every $\vb*k$, and, for the linear terminator, if $b_\ell^2 > b_{\ell-1}^2$, so that each fraction is a Nevanlinna function and $A(\vb*k,\omega)\geq 0$. For $z \to \omega + \ii 0^+$, the constant terminator gives a continuum on its cut plus isolated real poles, whereas the linear terminator gives a continuum without band edges. We require that the continuum and the poles together carry the weight $M_0=1$ to $10^{-4}$, that the poles carry at most $10^{-3}$, that $2\int\din{\omega}\, n_{\mathrm F}(\omega)A_{\mathrm{loc}}(\omega)$, with $n_{\mathrm F}$ the Fermi function, gives $n$ to $5\times10^{-3}$, and that $G_{\mathrm{loc}}(\ii\omega_\nu)$ from the fractions agrees with the Pad\'e-resummed series to $10^{-3}$ at every $\nu$. $A_{\mathrm{loc}}$ is the average of $A(\vb*k,\omega)$ over a single grid, whose size is chosen for each $U$ so that $A_{\mathrm{loc}}$ is converged to $1\%$: $L = 64$ at $U/t = 2$, where the peaks of $A(\vb*k,\omega)$ are narrowest, $L = 32$ at $U/t = 4$, and $L = 16$ at $U/t = 6$ and $16$. Figure~\ref{fig:spectral_intro}, at $U/t = 10$, uses $L = 16$ as well.

\bibliography{references}

\end{document}